%% file: main.tex
\documentclass{article}
\usepackage{fix-cm}

\usepackage[T1]{fontenc}
\usepackage{xcolor}
\usepackage{microtype}
\usepackage{graphicx}
\usepackage{booktabs}

\usepackage[accepted]{mlsys2025}
\makeatletter
\renewcommand{\Notice@String}{Preprint.}
\makeatother
\usepackage{amsmath}
\usepackage{amssymb}
\usepackage{tabularx}
\usepackage{multirow}
\usepackage{tikz}
\usetikzlibrary{positioning,arrows.meta,shapes.geometric,calc,decorations.pathreplacing,patterns}
\usepackage{pgfplots}
\pgfplotsset{compat=1.18}
\usepgfplotslibrary{groupplots}
\usepackage{enumitem}
\setlist{nosep,leftmargin=*}
\definecolor{mydarkblue}{rgb}{0,0.08,0.45}
\PassOptionsToPackage{hyphens}{url}
\usepackage{hyperref}
\usepackage{latexml}   
\hypersetup{
  pdftitle={Caesura: SLO-Aware Prefill Scheduling with Release-Aware Rollout for Bursty Traffic},
  pdfauthor={Zhixiang Zhou, Long Sha, Ming Chen, Yong Liu},
  pdfsubject={},
  pdfkeywords={},
  pdfborder=0 0 0,
  pdfpagemode=UseNone,
  colorlinks=true,
  linkcolor=mydarkblue,
  citecolor=mydarkblue,
  filecolor=mydarkblue,
  urlcolor=mydarkblue,
  pdfview=FitH
}

\definecolor{xblue}{HTML}{2A78D6}
\definecolor{xgrey}{HTML}{6B6A65}
\definecolor{xorange}{HTML}{EB6834}
\definecolor{xred}{HTML}{E34948}

\newcommand{\sys}{\textsc{Caesura}}
\DeclareMathOperator{\Hit}{Hit}
\DeclareMathOperator{\LRU}{LRU}
\DeclareMathOperator{\KV}{KV}
\mlsystitlerunning{\sys{}: SLO-Aware Prefill Scheduling for Bursty Traffic}

\begin{document}
\twocolumn[
\mlsystitle{\sys{}: SLO-Aware Prefill Scheduling\texorpdfstring{\\}{ }with Release-Aware Rollout for Bursty Traffic}

  \begin{mlsysauthorlist}
    \mlsysauthor{Zhixiang Zhou}{nyu,inno}
    \mlsysauthor{Long Sha}{inno}
    \mlsysauthor{Ming Chen}{inno}
    \mlsysauthor{Yong Liu}{nyu}
  \end{mlsysauthorlist}
  \mlsysaffiliation{nyu}{New York University}
  \mlsysaffiliation{inno}{Innoferra}
  \mlsyscorrespondingauthor{Zhixiang Zhou}{\mbox{zz4819@nyu.edu}, \mbox{zhixiang@innomatrix.ai}}
  \mlsyscorrespondingauthor{Long Sha}{\mbox{long@innomatrix.ai}}
  \mlsyscorrespondingauthor{Ming Chen}{\mbox{ming@innomatrix.ai}}
  \mlsyscorrespondingauthor{Yong Liu}{\mbox{yongliu@nyu.edu}}
  \mlsyskeywords{LLM serving, scheduling, SLO, prefix caching}

  \vskip 0.3in
\begin{abstract}
Long-context and agentic workloads make Time To First Token (TTFT) increasingly hard to guarantee because prompts are long, and traffic arrives in bursts. During bursts, serving engines such as SGLang lose most of their TTFT service-level objective (SLO) attainment to head-of-line blocking, both at admission and within chunked prefill. Out-of-order serving can remove this blocking, but optimal prefill scheduling solves a multi-dimensional knapsack problem at every step, and decisions are coupled across steps through the KV cache. We present \sys{}, which formulates prefill scheduling as a multi-step optimal control problem that orchestrates request bypass, preemption, SLO awareness and prefix reuse. \sys{} approximates the resulting dynamic program in two stages: a bounded greedy planner that optimizes a per-step surrogate of deadline misses, and a release-aware rollout that inserts short decode-only steps when predicted decode completions put more requests on time. Both run within the engine's step time. On a 400B-class open-source model served by two B300 GPUs, with production traffic and two public workloads, \sys{}'s planner meets a 3-s TTFT SLO for 1.7--4.2$\times$ more requests than the best tested SGLang scheduler, and the complete method raises attainment to 97.1\% on L-Eval and 88.5\% on Mooncake. The gains are consistent across models and hardware in testbed experiments and simulations.
\end{abstract}

]

\begin{NoHyper}\printAffiliationsAndNotice{}
\end{NoHyper}

\section{Introduction}
\label{sec:intro}
\begin{figure}[t]
\centering
\iflatexml
  \includegraphics[width=0.7\textwidth]{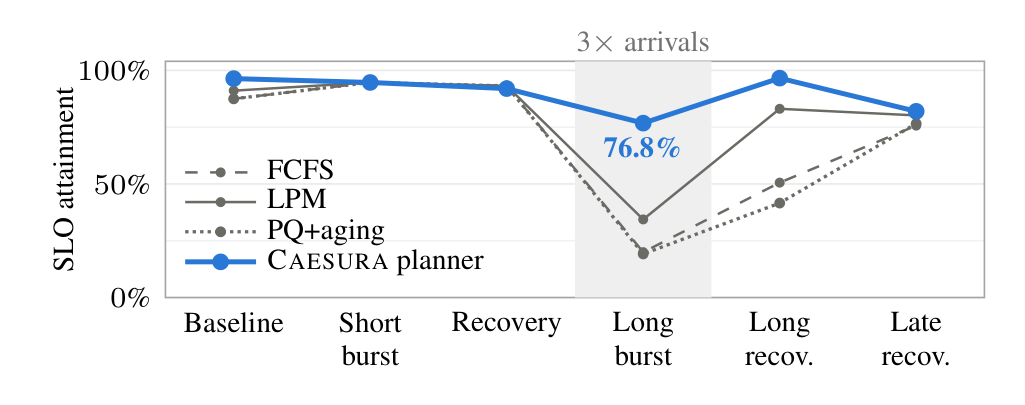}
\else
\begin{tikzpicture}
\begin{axis}[
  scale only axis, width=0.84\linewidth, height=2.0cm,
  xmin=0.5, xmax=6.5, ymin=0, ymax=104,
  xtick={1,...,6},
  xticklabels={Baseline, {Short\\burst}, Recovery, {Long\\burst}, {Long\\recov.}, {Late\\recov.}},
  x tick label style={font=\scriptsize, align=center},
  ytick={0,50,100}, minor ytick={25,75},
  yticklabel={\pgfmathprintnumber{\tick}\%},
  y tick label style={font=\scriptsize},
  ylabel={SLO attainment}, ylabel style={font=\scriptsize, yshift=-6pt},
  ymajorgrids, yminorgrids, grid style={black!8}, minor grid style={black!5},
  axis line style={black!35}, tick style={draw=none},
  legend style={font=\scriptsize, at={(0.015,0.04)}, anchor=south west,
                draw=none, fill=none, row sep=-3pt, inner sep=1pt},
  legend cell align=left,
  clip=false,
]
\fill[black!6] (axis cs:3.5,0) rectangle (axis cs:4.5,104);
\node[font=\scriptsize, text=black!55, anchor=south, inner sep=1.5pt] at (axis cs:4,104) {3$\times$ arrivals};
\addplot[xgrey, dashed, semithick, mark=*, mark size=0.9pt, mark options={solid}]
  coordinates {(1,87.5) (2,94.7) (3,93.2) (4,20.0) (5,50.6) (6,75.7)};
\addlegendentry{FCFS}
\addplot[xgrey, solid, semithick, mark=*, mark size=0.9pt]
  coordinates {(1,91.1) (2,94.7) (3,93.2) (4,34.4) (5,83.1) (6,80.2)};
\addlegendentry{LPM}
\addplot[xgrey, densely dotted, thick, mark=*, mark size=0.9pt, mark options={solid}]
  coordinates {(1,87.5) (2,94.7) (3,93.2) (4,19.2) (5,41.6) (6,76.6)};
\addlegendentry{PQ+aging}
\addplot[xblue, line width=1.2pt, mark=*, mark size=1.4pt]
  coordinates {(1,96.4) (2,94.7) (3,92.0) (4,76.8) (5,96.6) (6,82.0)};
\addlegendentry{\sys{} planner}
\node[font=\scriptsize\bfseries, text=xblue, anchor=north, inner sep=1pt] at (axis cs:4,73) {76.8\%};
\end{axis}
\end{tikzpicture}
\fi
\caption{Share of requests that meet a 3-s TTFT SLO by phase. In the long burst, all baselines lose most of their attainment, while \sys{}'s planner keeps 77\%.}
\label{fig:motivation}
\end{figure}

Contemporary LLMs increasingly serve long-context applications such as multi-turn chat, tool-using agents and question answering over long documents. In our production traffic, agents send over 90\% of requests, and prompts average 107k tokens. Such long prompts raise the Time to First Token (TTFT): users see no output until every uncached prompt token has been  prefilled. Worse, agents dispatch tools and sub-agents in parallel and many users can be active at the same time, so requests arrive in bursts and compete for limited prefill capacity and KV cache space. {\bf In-order Serving} in engines such as SGLang~\cite{sglang} and vLLM~\cite{vllm} compounds this pressure through head-of-line (HOL) blocking at two levels. A long, uncached prompt that does not fit in the KV cache blocks the smaller requests behind it, and once admitted, its chunked prefill keeps them waiting for  multiple steps. Figure~\ref{fig:motivation} replays production traffic on a 400B-class open-source mixture-of-experts (MoE) model served by two NVIDIA B300 GPUs. When arrivals triple, the attainment of a 3-s TTFT service-level objective (SLO) falls from about 90\% to below 35\% for all  SGLang schedulers, and recovers slowly.

Relieving HOL blocking necessitates {\bf Out-of-Order Serving}:  {\it Request Bypass}~\cite{beyondprediction,plaserve,fastserve,ltr} lets smaller requests overtake a long request at the head;  {\it Preemption}~\cite{flowprefill,andes,aptserve} pauses a started prefill to serve requests that are closer to their deadlines. While out-of-order serving opens up the scheduling solution space, optimal prefill scheduling faces unprecedented challenges. At each step, prefill scheduling solves a {\it Multi-dimensional Knapsack (MKP)} problem by choosing which prefill requests/chunks go into one step's batch under multiple resource constraints on token/request budgets and available KV-cache memory. The scheduling decisions are {\it strongly coupled across steps and requests}. The prefill work scheduled in a step both advances the scheduled requests and sets the step’s duration, which every waiting request pays. SLO attainment therefore results from decisions accumulated over many steps. The KV cache couples decisions further: computed pages shorten later prefix-sharing prompts, and finished decodes free space for new prefills. As a result, ad hoc, heuristic-driven scheduling solutions are inadequate to address these strong spatial and temporal couplings.

{\it To close this gap, we present \sys{}, which formulates prefill scheduling as an optimal control problem over multiple steps, rather than a sequence of isolated per-step optimizations, and derives from it tractable algorithms for online deployment.} The couplings are captured by the evolution of the system state: waiting and running requests, available compute and memory, and the KV cache with its prefix contents. Each decision must satisfy the current step’s constraints while accounting for its effect on later steps. The control objective directly counts TTFT deadline misses, with per-request deadlines supporting {\it differentiated services} with mixed SLOs. An exact online solution is out of reach. \sys{} approximates it in two stages. A greedy planner schedules each step with a surrogate that rewards on-time first tokens, charges new misses and anticipates future ones. A release-aware rollout~\cite{bertsekas1997rollout} then improves on the planner by strategically inserting short decode-only steps that speed up decode completions and the KV cache they release, putting more requests on time. Through the design, implementation and evaluation of \sys{}, this paper makes four contributions:
\begin{itemize}
\item {\bf Characterization.} We show that bursty long-context traffic collapses TTFT SLO attainment through head-of-line blocking at two levels, admission and chunked prefill, and that prefill decisions are coupled within and across steps through step durations and the KV cache.

\item {\bf Formulation.} We formulate prefill scheduling as a multi-step optimal control problem that jointly orchestrates request bypass, preemption, SLO awareness and prefix reuse over a two-tier KV cache. Its objective counts TTFT deadline misses directly and supports mixed SLOs.

\item {\bf Algorithms.} We approximate the resulting dynamic program with a greedy planner, whose bounded search reaches the per-step optimum in 99.6\% of steps, and a release-aware rollout that improves on it. Both run within the engine's step time.  %

\item {\bf Implementation and evaluation.} We implement \sys{} as an SGLang overlay with no model or kernel changes. On the 400B-class model served by two NVIDIA B300 GPUs, with production traffic and two public workloads, \sys{}'s planner meets a 3-s TTFT SLO for 1.7--4.2$\times$ more requests than the best tested SGLang scheduler. The complete method raises attainment to 97.1\% on L-Eval~\cite{leval} and 88.5\% on Mooncake~\cite{mooncake}. Consistent gains are also obtained on other models and hardware.
\looseness=-1
\end{itemize}

\section{Background and Challenges}
\label{sec:bg}

\subsection{Mixed Batching of Prefill and Decode}
\label{sec:bg-serving}
An LLM request is processed in two phases: a \emph{prefill} phase that processes the input prompt, followed by a \emph{decode} phase that generates output tokens. LLM serving engines process active requests in batches and run one forward pass, or step, at a time~\cite{orca}. With {\it mixed batching}, one batch consists of prefills of new prompts together with decodes of running requests.
Prefilling a long prompt stalls the decode requests co-scheduled in the same batch. To mitigate this, most modern mixed-batching frameworks split long prompts into smaller chunks, a technique known as {\it chunked prefill}~\cite{sarathi}.

To maintain low Time Per Output Token (TPOT) and high token goodput, we prioritize decodes over prefills. Once decoding begins, a request is scheduled in every step and occupies its KV cache and request slot until it finishes. The scheduler therefore controls only the prefill portion of each batch. At the beginning of each step, it schedules a subset of prefill requests to the batch and determines the number of prompt tokens to compute for each scheduled request. Prefill scheduling matters the most during bursts, when running decodes hold much of the KV cache and many request slots.

\subsection{In-order Serving and HOL Blocking}
SGLang~\cite{sglang} and vLLM~\cite{vllm} by default employ {\bf in-order serving}, e.g., {\it First Come First Serve (FCFS)} and {\it Longest Prefix Match (LPM)}. FCFS sorts queued prefill requests only based on their arrival time, totally ignoring the cached prompt prefixes. LPM sorts prefill requests by their cached prefix lengths, so that the requests that reuse the most cache are scheduled first. Both policies sequentially admit prefill requests subject to the batch's total token and request budgets and the available KV cache space, and stop at the first request that cannot fit.

\begin{figure}[t]
  \centering
\iflatexml
  \includegraphics[width=0.7\textwidth]{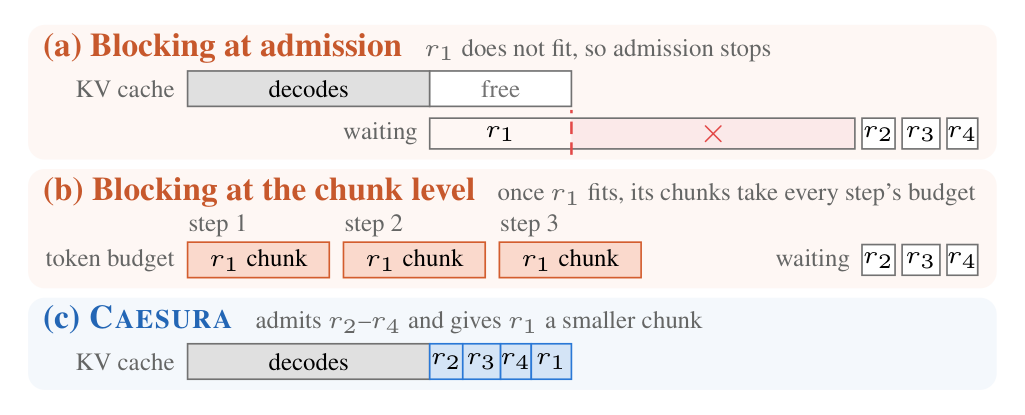}
\else
  \providecommand{\figfont}{\fontsize{8}{9.6}\selectfont}%
  \providecommand{\figsmall}{\fontsize{6}{7.2}\selectfont}%
  \begin{tikzpicture}[x=1cm, y=1cm, font=\figfont,
      lbl/.style={font=\figsmall, inner sep=1pt},
      note/.style={font=\figsmall, text=black!60, inner sep=1pt},
      hdr/.style={font=\figfont\bfseries, anchor=base west, inner sep=0pt},
      hnote/.style={font=\figsmall, text=black!60, anchor=base west, inner sep=0pt},
      others/.style={fill=black!12, draw=black!55},
      gfree/.style={fill=white, draw=black!55},
      opre/.style={fill=xorange!25, draw=xorange!90!black},
      bpre/.style={fill=xblue!20, draw=xblue},
    ]
    \fill[xorange!5, rounded corners=4pt] (0,2.35) rectangle (8.2,3.49);
    \node[hdr, text=xorange!85!black] (ha) at (0.12,3.23) {(a) Blocking at admission};
    \node[hnote] at ([xshift=5pt]ha.base east) {$r_1$ does not fit, so admission stops};
    \node[note, anchor=east] at (1.28,2.95) {KV cache};
    \draw[others] (1.35,2.80) rectangle (3.40,3.10) node[midway, lbl] {decodes};
    \draw[gfree] (3.40,2.80) rectangle (4.60,3.10) node[midway, lbl, text=black!55] {free};
    \node[note, anchor=east] at (3.34,2.57) {waiting};
    \fill[xred!12] (4.60,2.44) rectangle (7.00,2.70);
    \draw[black!55] (3.40,2.44) rectangle (7.00,2.70);
    \node[lbl] at (4.00,2.57) {$r_1$};
    \node[text=xred, inner sep=0pt] at (5.80,2.57) {$\times$};
    \draw[xred, densely dashed, line width=0.6pt] (4.60,2.39) -- (4.60,2.77);
    \draw[gfree] (7.06,2.44) rectangle (7.34,2.70) node[midway, lbl] {$r_2$};
    \draw[gfree] (7.40,2.44) rectangle (7.72,2.70) node[midway, lbl] {$r_3$};
    \draw[gfree] (7.78,2.44) rectangle (8.04,2.70) node[midway, lbl] {$r_4$};
    \fill[xorange!5, rounded corners=4pt] (0,1.26) rectangle (8.2,2.27);
    \node[hdr, text=xorange!85!black] (hb) at (0.12,2.01) {(b) Blocking at the chunk level};
    \node[hnote] at ([xshift=5pt]hb.base east) {once $r_1$ fits, its chunks take every step's budget};
    \node[note, anchor=east] at (1.28,1.50) {token budget};
    \foreach \k/\x in {1/1.35, 2/2.67, 3/3.99} {
      \node[note, anchor=south west, inner sep=0pt] at (\x,1.69) {step \k};
      \draw[opre] (\x,1.35) rectangle ++(1.2,0.30) node[midway, lbl] {$r_1$ chunk};
    }
    \node[note, anchor=east] at (7.00,1.50) {waiting};
    \draw[gfree] (7.06,1.37) rectangle (7.34,1.63) node[midway, lbl] {$r_2$};
    \draw[gfree] (7.40,1.37) rectangle (7.72,1.63) node[midway, lbl] {$r_3$};
    \draw[gfree] (7.78,1.37) rectangle (8.04,1.63) node[midway, lbl] {$r_4$};
    \fill[xblue!5, rounded corners=4pt] (0,0.40) rectangle (8.2,1.18);
    \node[hdr, text=xblue!85!black] (hc) at (0.12,0.92) {(c) \sys{}};
    \node[hnote] at ([xshift=5pt]hc.base east) {admits $r_2$--$r_4$ and gives $r_1$ a smaller chunk};
    \node[note, anchor=east] at (1.28,0.64) {KV cache};
    \draw[others] (1.35,0.49) rectangle (3.40,0.79) node[midway, lbl] {decodes};
    \draw[bpre] (3.40,0.49) rectangle (3.68,0.79) node[midway, lbl] {$r_2$};
    \draw[bpre] (3.68,0.49) rectangle (4.00,0.79) node[midway, lbl] {$r_3$};
    \draw[bpre] (4.00,0.49) rectangle (4.26,0.79) node[midway, lbl] {$r_4$};
    \draw[bpre] (4.26,0.49) rectangle (4.60,0.79) node[midway, lbl] {$r_1$};
  \end{tikzpicture}%
\fi
  \caption{In-order Serving Leads to Head-of-Line Blocking at two levels: (a) at admission and (b) at the chunk level. (c) \sys{} admits $r_2$--$r_4$ at once and advances $r_1$ with a chunk that fits.}
  \label{fig:hol}
\end{figure}

\begin{figure*}[t]
  \centering
\iflatexml
  \includegraphics[width=\textwidth]{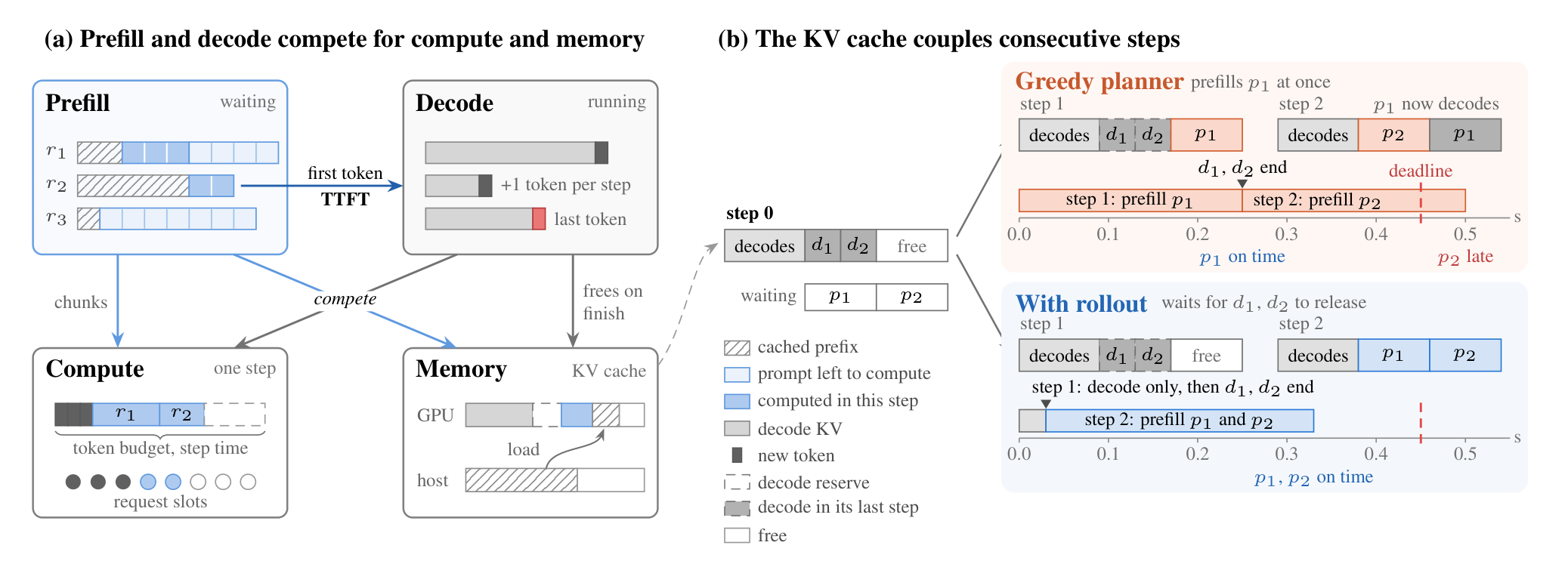}
\else
  \input{sec2_model_figure.tex}
\fi
  \caption{Prefill scheduling in a serving engine. (a) In every step, prefill and decode compete for the compute of the step and for the KV cache in memory. (b) The KV cache couples consecutive steps. The running decodes leave room for only one of $p_1$ and $p_2$. The greedy planner prefills $p_1$ at once, so $d_1$ and $d_2$ free their KV only after a 0.25-s step and $p_2$ misses its deadline. A more strategic rollout first runs one 0.03-s decode-only step, after which both $p_1$ and $p_2$ are scheduled to meet their deadlines.}
  \label{fig:model}
\end{figure*}

While simple, in-order serving leads to {\it head-of-line blocking} at two levels. In Figure~\ref{fig:hol}(a), a cold long prompt at the head of the queue cannot be admitted due to insufficient KV cache space. The subsequent smaller requests that may fit in are also blocked. In Figure~\ref{fig:hol}(b), at the chunk level, when the cold prompt is admitted after enough KV cache is released, its long prompt is divided into multiple chunks that are prefilled across multiple steps, further blocking small requests behind it. During a burst both barriers persist, leading to low TTFT SLO attainment for small requests.

\subsection{Challenges: Multi-dimensional Knapsack, Multi-step and Multi-request Couplings}
{\it Request Bypass and Preemption} remove both barriers with {\bf out-of-order serving}, as Figure~\ref{fig:hol}(c) shows. Bypass lets a request that fits overtake a head request that does not, and preemption pauses a started prefill to serve more ``urgent'' requests. Yet choosing which requests and chunks go into each batch becomes a {\it Multi-dimensional Knapsack} problem under multiple resource constraints.
As illustrated in Figure~\ref{fig:model}(a),
prefill chunks share the compute with the running decodes. Each running decode takes one token and one request slot, and the prefill chunks must fit in what remains. The chunks also set how long the step takes. This duration grows with the prompt tokens that the step computes and with the cached prefix that each chunk attends to.
Prefills also share memory with decodes.  In our SGLang deployment with HiCache~\cite{hicache}, memory has two tiers, namely GPU HBM and host memory. The running decodes keep their own KV and a reserve for the tokens to be generated in HBM. Each scheduled prefill request needs new HBM pages for its chunk, and its cached prefix must be loaded in HBM. If its prefix is cached only in host memory, its KV cache must first be transferred to HBM, and this transfer latency adds to the step time.

The decisions are also coupled across steps and requests, through the step duration and the KV cache. The TTFT of a request accumulates over the steps until its prefill completes, and the prefill work of each step delays every request that still waits. For SLO attainment, the urgency of a request at a step thus depends on the tokens prefilled and the time elapsed in all earlier steps. Through the KV cache, the pages computed in a step reduce the compute and memory of later prefix-sharing requests, and a finished decode releases its KV for new prefills. Figure~\ref{fig:model}(b) illustrates a counter-intuitive  example where greedily packing a prefill request $p_1$ into a batch prolongs the step, delays decode completion and KV release, and consequently leads to a deadline miss of a waiting request $p_2$. A more strategic schedule is to let the decodes complete and release KV cache early so that $p_1$ and $p_2$ get scheduled together to avoid deadline misses.
These strong spatial and temporal  couplings make it essential to study prefill scheduling as an {\it optimal control problem}.

\section{Optimal Prefill Control}
\label{sec:model}

\subsection{Discrete-Time State-Space Model}
\label{sec:model-system}
The serving instance runs over time steps $j = 0, 1, \dots$, and step $j$ starts at time $t_j$. The waiting set $W_j$ holds the requests that have not received their first tokens by $t_j$, and the running set $R_j$ holds the requests in their decoding phase. Request $i$ arrives at $a_i$ with a prompt of $L_i$ tokens. Under a TTFT SLO of $D_i$, its first token is due at $d_i = a_i + D_i$. The engine keeps the KV of earlier prompts as a prefix cache $\mathcal{K}_j$ in pages of $b$ tokens in GPU HBM and host memory. Request $i$ reuses a cached prefix of $\Hit(i, \mathcal{K}_j)$ tokens and has $u_{j,i}$ uncached prompt tokens left to compute at step $j$. A step computes one token for each running decode together with the scheduled prompt tokens, subject to  a budget of $B$ tokens and $N$ requests in total. At $t_j$ the KV cache has $A_j$ tokens that are free or evictable.

The prefill schedule $x_j = (x_{j,i})_{i \in W_j}$ determines the number of prompt tokens of each waiting request to compute in step $j$, and $x_j = \mathbf{0}$ is a decode-only step. At step $j$, the set of scheduled requests is $\mathcal{P}_j(x_j) = \{ i : x_{j,i} > 0 \}$, among which a subset $\mathcal{C}_j(x_j) = \{ i : x_{j,i} = u_{j,i} \}$ will complete their prefills and receive their first output tokens. Two functions give the cost of a decision. $T_j(x_j)$ is the modeled duration of the step, and $\KV_j(x_j)$ is the KV that $x_j$ needs for the tokens it computes, the cached prefixes it pins, the host prefixes it loads, and the output of the requests it completes. $\rho(R_j)$ reserves KV for the growing decodes. Each step reveals the arrivals $\mathcal{V}_j$ and the decodes $\mathcal{F}_j \subseteq R_j$ that finish. Appendix~\ref{app:full-formulation} states the assumptions of the model, and Appendix~\ref{app:model} gives the exact form of $T_j$ and $\KV_j$.

\subsection{Optimal Control Problem}
\label{sec:model-problem}

Given a finite control horizon $H$ in which all arrivals and output lengths are known, prefill control chooses a schedule sequence $\{x_j, 0 \le j \le H\}$ so that as few requests as possible miss their SLO.
\begin{subequations}\label{eq:prog}
  \begin{align}
    \min_{\{x_j, 0 \le j \le H\}}\ \ & \textstyle\sum_{j = 0}^H \Big|\{ i \in W_j : t_j \le d_i < t_{j+1} \}\Big| \label{eq:dp-objective}\\
    \text{s.t.}\ \ & x_{j,i} \in \mathcal{Q}_{j,i}, \quad \forall i \in W_j, \label{eq:P-chunk}\\
    & \textstyle\sum_{i \in W_j} x_{j,i} \le B - |R_j|, \label{eq:P-tok}\\
    & |\mathcal{P}_j(x_j)| \le N - |R_j|, \label{eq:P-batch}\\
    & T_j(x_j) \le T_{\max},\quad\text{if }x_j\ne\mathbf{0}, \label{eq:P-time}\\
    & \KV_j(x_j) < \max\{0,A_j - \rho(R_j)\}, \label{eq:P-kv}\displaybreak[0]\\
    & t_{j+1} = t_j + T_j(x_j), \label{eq:P-clock}\\
    & W_{j+1} = \big( W_j \setminus \mathcal{C}_j(x_j) \big) \cup \mathcal{V}_j, \label{eq:P-wait}\\
    & R_{j+1} = \big( R_j \setminus \mathcal{F}_j \big) \cup \mathcal{C}_j(x_j), \label{eq:P-run}\\
    & \mathcal{K}_{j+1} = \LRU(\mathcal{K}_j, x_j), \label{eq:P-cache}
  \end{align}
\end{subequations}
where every constraint holds for every step $0 \le j \le H$, $\mathcal{Q}_{j,i} = \{0,\ u_{j,i}\} \cup \{\, kb : k \in \mathbb{Z}_{>0},\ kb < u_{j,i} \,\}$, and $S_j = (t_j, W_j, R_j, \mathcal{K}_j, (o_m)_{m \in R_j})$ is the state at $t_j$. $o_m$ is the number of tokens that decode $m$ has generated.

The objective~(\ref{eq:dp-objective}) sums up the numbers of requests that miss their  SLOs at each step. Constraint~(\ref{eq:P-chunk}) lets a request compute whole pages of its remaining prompt or all of it. The scheduled prefills must fit within the token budget (\ref{eq:P-tok}) and request slots (\ref{eq:P-batch}) left over by the running decodes. Constraint~(\ref{eq:P-time}) enforces that the estimated duration of the step does not exceed $T_{\max}$. Constraint~(\ref{eq:P-kv}) enforces that the KV cache space that the batch needs stays strictly below the residual capacity after the decode reserve.
Constraints~(\ref{eq:P-clock})--(\ref{eq:P-cache}) describe system state evolution over steps. The modeled duration of a step advances the clock, and the arrivals of the step join the waiting set. A completed prefill request leaves the waiting set and starts decoding.
The completed decode requests release their request slots and KV, and the newly computed pages enter the cache.

\begin{figure*}[t]
  \centering
\iflatexml
  \includegraphics[width=\textwidth]{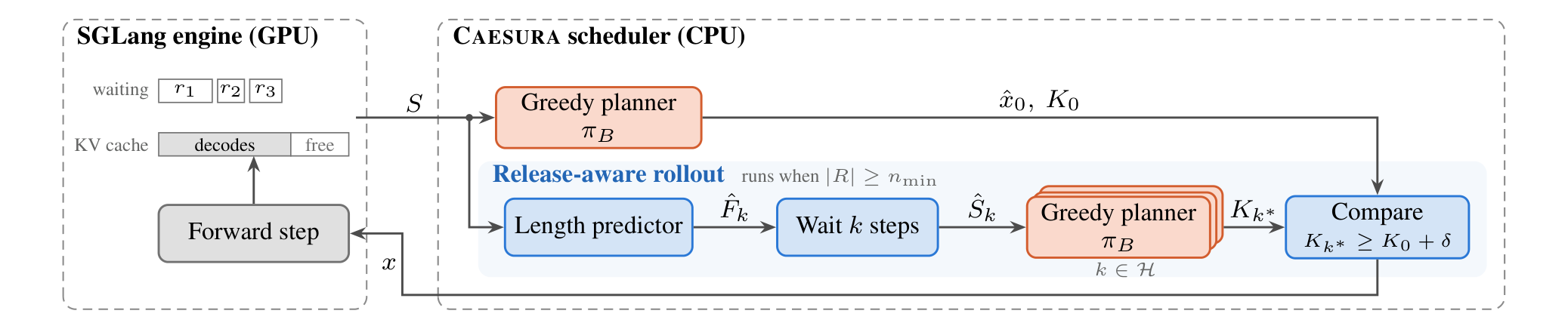}
\else
  \providecommand{\figfont}{\fontsize{8}{9.6}\selectfont}%
  \providecommand{\figsmall}{\fontsize{6}{7.2}\selectfont}%
  \begin{tikzpicture}[x=1cm, y=1cm, font=\figfont,
      blk/.style={rounded corners=3pt, line width=0.7pt, align=center, inner sep=2pt, minimum height=0.64cm},
      plan/.style={blk, fill=xorange!25, draw=xorange!90!black},
      roll/.style={blk, fill=xblue!20, draw=xblue},
      eng/.style={blk, fill=black!12, draw=black!55},
      grp/.style={draw=black!45, densely dashed, rounded corners=4pt, line width=0.5pt},
      ttl/.style={font=\figfont\bfseries, anchor=base west, inner sep=0pt},
      hnote/.style={font=\figsmall, text=black!60, anchor=base west, inner sep=0pt},
      lbl/.style={font=\figsmall, inner sep=1pt},
      note/.style={font=\figsmall, text=black!60, inner sep=1pt},
      sig/.style={font=\figfont, inner sep=1.5pt},
      link/.style={-{Stealth[length=1.8mm, width=1.4mm]}, line width=0.7pt, draw=black!70},
      others/.style={fill=black!12, draw=black!55},
      gfree/.style={fill=white, draw=black!55},
    ]
    \draw[grp] (0,0) rectangle (3.4,3.25);
    \node[ttl] at (0.15,2.98) {SGLang engine (GPU)};
    \node[note, anchor=east] at (1.0,2.45) {waiting};
    \draw[gfree] (1.07,2.32) rectangle (1.67,2.58) node[midway, lbl] {$r_1$};
    \draw[gfree] (1.73,2.32) rectangle (2.03,2.58) node[midway, lbl] {$r_2$};
    \draw[gfree] (2.09,2.32) rectangle (2.45,2.58) node[midway, lbl] {$r_3$};
    \node[note, anchor=east] at (1.0,1.85) {KV cache};
    \draw[others] (1.07,1.72) rectangle (2.55,1.98) node[midway, lbl] {decodes};
    \draw[gfree] (2.55,1.72) rectangle (3.2,1.98) node[midway, lbl, text=black!55] {free};
    \node[eng, minimum width=2.13cm] (step) at (2.135,0.85) {Forward step};
    \draw[link] (step.north) -- (2.135,1.72);
    \draw[grp] (4.2,0) rectangle (16.15,3.25);
    \node[ttl] at (4.35,2.98) {\sys{} scheduler (CPU)};
    \node[plan, minimum width=2.3cm] (pnow) at (6.0,2.15) {Greedy planner\\[-1pt]$\pi_B$};
    \fill[xblue!5, rounded corners=4pt] (4.65,0.36) rectangle (15.95,1.66);
    \node[ttl, text=xblue!85!black] (hr) at (4.8,1.43) {Release-aware rollout};
    \node[hnote] at ([xshift=5pt]hr.base east) {runs when $|R| \ge n_{\min}$};
    \node[roll, minimum width=2.1cm] (pred) at (6.0,0.92) {Length predictor};
    \node[roll, minimum width=1.8cm] (wait) at (8.9,0.92) {Wait $k$ steps};
    \foreach \d in {0.14,0.07} \draw[plan] (10.8+\d,0.6+\d) rectangle (12.85+\d,1.24+\d);
    \node[plan, minimum width=2.05cm] (pk) at (11.825,0.92) {Greedy planner\\[-1pt]$\pi_B$};
    \node[lbl, anchor=north, text=black!60] at (11.9,0.57) {$k \in \mathcal{H}$};
    \node[roll, minimum width=2.05cm] (cmp) at (14.725,0.92) {Compare\\[-1pt]{\figsmall $K_{k^*} \ge K_0 + \delta$}};
    \fill[black!70] (4.55,2.15) circle (0.04);
    \draw[link] (3.28,2.15) -- node[sig, above, pos=0.42] {$S$} (pnow.west);
    \draw[link] (4.55,2.15) |- (pred.west);
    \draw[link] (pred) -- node[sig, above] {$\hat{F}_k$} (wait);
    \draw[link] (wait) -- node[sig, above] {$\hat{S}_k$} (pk);
    \draw[link] ([xshift=0.14cm]pk.east) -- node[sig, above] {$K_{k^*}$} (cmp.west);
    \draw[link] (pnow.east) -- node[sig, above, pos=0.5] {$\hat{x}_0,\ K_0$} (14.725,2.15) -- (cmp.north);
    \draw[link] (cmp.south) -- (14.725,0.16) -- (3.8,0.16) -- node[sig, left] {$x$} (3.8,0.85) -- (step.east);
  \end{tikzpicture}%
\fi
  \caption{Per-step scheduling of \sys{}. The greedy planner $\pi_B$ schedules a batch $\hat{x}_0$ that serves $K_0$ requests on time. When at least $n_{\min}$ decodes run, the release-aware rollout predicts the decodes $\hat{F}_k$ that finish within $k$ decode-only steps and runs $\pi_B$ again in the predicted state $\hat{S}_k$. \sys{} runs one decode-only step if waiting serves at least $\delta$ more requests on time, and $\hat{x}_0$ otherwise.}
  \label{fig:arch}
\end{figure*}

\subsection{Dynamic Program Formulation}
\label{sec:model-dp}
The finite-horizon control problem can be generalized to an infinite-horizon dynamic program formulation.
At step $j$, the controller observes the state $S_j$, chooses a decision from $\mathcal{X}(S_j)$ defined by~(\ref{eq:P-chunk})--(\ref{eq:P-kv}), and pays the local cost of
\begin{equation}
  c(S_j, x_j) = \big| \{ i \in W_j : t_j \le d_i < t_{j+1} \} \big|.
  \label{eq:dp-cost}
\end{equation}
Constraints~(\ref{eq:P-clock})--(\ref{eq:P-cache}) then define the state transition $S_{j+1} = f(S_j, x_j, \omega_j)$, where $\omega_j = (\mathcal{V}_j, \mathcal{F}_j)$ is the exogenous input of the step. The optimal value function $J^*(S)$ of~(\ref{eq:prog}) from a state $S$ satisfies the Bellman equation
\begin{equation}
  J^*(S) = \min_{x \in \mathcal{X}(S)} \Big( c(S, x) + \mathbb{E}_{\omega}\big[ J^*\big( f(S, x, \omega) \big) \big] \Big).
  \label{eq:bellman}
\end{equation}
The first term penalizes the requests that pass their deadlines during the current step. The second term, {\it the expected cost-to-go}, accounts for the future impact of the current decision.

Solving~(\ref{eq:bellman}) exactly online is out of reach. It needs the new request arrival law and the decode output length distribution. It is computationally prohibitive to search over the large cache state and a combinatorial action space.
\section{Greedy Planning and Release-Aware Rollout}
\label{sec:sched}

\sys{} approximately solves the Bellman equation~(\ref{eq:bellman}) online with a greedy planner $\pi_B$ and a release-aware rollout, and Figure~\ref{fig:arch} shows how the two stages work together.

\subsection{Greedy Planner}
\label{sec:greedy}

\subsubsection{Per-Step Objective}
\label{sec:sched-problem}

At step $j$, let $E_j = \{ i \in W_j : d_i \ge t_j \}$ be the waiting requests that can still meet their SLO. The planner approximately solves
\begin{equation}
  \min_{x_j \in \mathcal{X}(S_j)}\ \hat{J}(x_j) = M(x_j) - K(x_j) + \lambda\, \Phi(x_j),
  \label{eq:P}
\end{equation}
where
\begin{equation}
  \begin{aligned}
    K(x_j) &= \big|\{ i \in E_j \cap \mathcal{C}_j(x_j) : t_j + T_j(x_j) \le d_i \}\big|,\\
    M(x_j) &= \big|\{ i \in E_j : t_j + T_j(x_j) > d_i \}\big|.
  \end{aligned}
  \label{eq:KM}
\end{equation}
$K(x_j)$ and $M(x_j)$ count the number of requests that would complete on time or  miss their deadlines respectively in step $j$ based on the step duration $T_j(x_j)$ estimated by  (\ref{eq:steptime}). Each request in $E_j$  thus receives an reward (cost $-1$) if it completes on time, a penalty (cost $1$) if it becomes late, and cost $0$ if it can still has potential to make its deadline. \looseness=1

Besides accounting for requests that make or miss their deadlines in the current step, greedy planner also plans for the SLO attainment likelihoods of the other waiting requests in future steps. A waiting request is likely to miss its deadline later when much of its prompt remains and its deadline is near. The terminal cost function $\Phi(x_j)$ combines these two signals over the waiting requests,
\begin{equation}
 \Phi(x_j) = \frac{\sum_{i \in W_j} w_{ij}\, r'_i(x_j) / r_i(x_j)}{\sum_{i \in W_j} w_{ij}},
 \label{eq:phi}
\end{equation}
where $r_i(x_j)$ and $r'_i(x_j)$ are the prompt tokens of request $i$ that remain before and after step $j$ under schedule $x_j$, and $r'_i(x_j) = 0$ if $i$ completes in step $j$. The remaining tokens exclude cache hits on the GPU but include hits in host memory, which must still be loaded. The ratio $1-r'_i(x_j)/r_i(x_j)$ is the relative prefill progress of request $i$ in step $j$. For $i \in E_j$, the weight $w_{ij} = 1/\max(d_i - t_j,\ \epsilon)$ is the urgency that grows as the deadline nears.
Minimizing $\Phi(x_j)$ therefore prioritizes progress on requests closer to their deadlines, as a surrogate for SLO attainment in future steps. In addition, if serving request $i$ can generate KV pages that will benefit another waiting request $k$ sharing prefix with $i$, $r'_k(x_j)$ will also decrease even if $k$ is not served directly.
Therefore, minimizing $\Phi(x_j)$ further  favors a request sharing longer prefixes with other waiting requests. For more details on the formulation, please refer to Appendix~\ref{app:model}. \looseness=1

\subsubsection{Solving the Per-Step Problem}
\label{sec:sched-solve}

To solve~(\ref{eq:P}), one needs to  select an optimal subset of the waiting requests and an optimal chunk size for each. Its search space grows exponentially with the queue length and the remaining prompt lengths. An exact search over $\prod_{i \in W_j} |\mathcal{Q}_{j,i}|$ candidate solutions is possible but slow, and the  scheduling time becomes the bottleneck. The planner therefore takes one exact shortcut and otherwise searches heuristically under a fixed solving budget.
The shortcut is a {\it decode-only}  certificate.
If no waiting request alone fits with its smallest chunk, then no prefill can be scheduled and the step is decode-only. This case is common during a decode burst, when the KV cache is full. \looseness=1

Otherwise, the planner searches in two rounds, as Algorithm~\ref{alg:planner} shows. The first round fills candidate batches greedily, scanning the waiting requests in different orders, for example by urgency or by age. Each fill also follows a chunk mode, which sets the chunk sizes it tries for each request. For example, one mode takes the largest chunk that fits, whereas another takes either the whole remainder or a single page. The second round is a local search around the best of these batches. Each move changes one or two requests, for example by adding a request that the batch left out or by enlarging a scheduled chunk. The planner scores every candidate by~(\ref{eq:P}), including the decode-only step when decodes run, and returns the best. Appendix~\ref{app:loop} gives the details of the search.
\begin{algorithm}[t]
  \caption{Planner, one step of Problem~(\ref{eq:P})}
  \label{alg:planner}
  \small
  \begin{algorithmic}[1]
    \REQUIRE waiting set $W$, running set $R$, limits $B, N, A - \rho(R), T_{\max}$
    \IF{no $i \in W$ satisfies (\ref{eq:P-tok}), (\ref{eq:P-batch}) and (\ref{eq:P-kv}) with $x_i = \min(b, u_i)$}
    \STATE \textbf{return} $\mathbf{0}$ \COMMENT{decode-only certificate}
    \ENDIF
    \STATE $x^* \gets \mathbf{0}$ if $R \neq \emptyset$, else first feasible minimal chunk
    \FORALL{orders $o$ and chunk modes $c$}
    \STATE $x \gets$ greedy fill of $W$ in order $o$ and mode $c$
    \STATE \textbf{if} $\hat{J}(x) < \hat{J}(x^*)$ \textbf{then} $x^* \gets x$
    \ENDFOR
    \FORALL{local moves $x$ of $x^*$}
    \STATE \textbf{if} $x$ is feasible and $\hat{J}(x) < \hat{J}(x^*)$ \textbf{then} $x^* \gets x$
    \ENDFOR
    \STATE \textbf{return} $x^*$
  \end{algorithmic}
\end{algorithm}
\subsubsection{What a Greedy Planner Cannot See}
\label{sec:rollout-example}
The planner uses $\Phi(x)$ as a request-level surrogate for future SLO attainment, extrapolating progresses of the current step from the remaining tokens and time to deadline. However, this surrogate does not predict how KV-cache occupancy and request-slot availability will evolve in future  steps, nor how these resource changes affect subsequent scheduling decisions. For example, the planner accounts for the immediate cost of a decode-only step where no waiting request receives its first token, and no additional tokens are computed. Yet it does not credit the capacity that  finishing decodes release for later prefills. As Figure~\ref{fig:model}(b) shows, near capacity, the planner can therefore favor a thin prefill step carrying only a few hundred tokens over a short wait. A few short decode-only steps would instead release enough KV space and request slots sooner to start a larger prefill batch, allowing more requests to receive their first tokens before their deadlines. We therefore introduce a  release-aware rollout to predict these resource changes and evaluate their effect on future SLO attainment.

\subsection{Release-Aware Rollout}
\label{sec:rollout}

\subsubsection{Policy Improvement through  Rollout}
\label{sec:rollout-def}

A rollout improves a base policy by lookahead~\cite{bertsekas1997rollout}. Let $J_{\pi}(S)$ be the expected number of misses when a policy $\pi$ runs from state $S$ on. In state $S$, a rollout evaluates a subset $\mathcal{U}(S) \subseteq \mathcal{X}(S)$ of candidate actions at the current step by assuming the base policy $\pi_B$ controls the future steps, and executes the best candidate,
\begin{equation}
  \tilde{\pi}(S) = \operatorname*{arg\,min}_{x \in \mathcal{U}(S)} \Big( c(S, x) + \mathbb{E}_{\omega}\big[ J_{\pi_B}\big( f(S, x, \omega) \big) \big] \Big).
  \label{eq:rollout}
\end{equation}
Compared with Bellman equation~(\ref{eq:bellman}), the rollout replaces the unknown optimal cost $J^*$ with the cost of the base policy, estimated by running $\pi_B$ forward for a fixed window.
A rollout can work with different candidate subsets $\mathcal{U}(S)$ and base policies $\pi_B$. A candidate can be a decode-only step, or a schedule from existing policies, e.g. FCFS, LPM, or even the planner itself. Any scheduler can also act as the base policy. Customized rollout trades off planning complexity and scheduling overhead with performance improvement.

\subsubsection{Rollout in \sys{}}
\label{sec:rollout-policy}
Under bursty decodes, a simple yet effective non-greedy planning is to run a few decode-only steps to let decodes finish early to release their KV and request slots. \sys{} therefore uses a truncated approximation inspired by~(\ref{eq:rollout}), with its planner $\pi_B$ as the base policy and waiting for $k$ decode-only steps as candidates.
Specifically, let $\ell_m$ be the remaining output length for running decode $m$. Candidate $k \in \{0\} \cup \mathcal{H}$ runs $k$ decode-only steps and then lets the greedy planner take over, where $\mathcal{H}$ is a small set of wait lengths and $k = 0$ runs the planner now. After $k$ decode-only steps, the decodes $F_k = \{ m \in R : \ell_m \le k \}$ would have finished, and the system state would evolve to
\begin{equation}
  \hat{S}_k = \big( t + k\,T(\mathbf{0}),\ W_k,\ R \setminus F_k,\ \mathcal{K}_k \big),
  \label{eq:predicted}
\end{equation}
in which the request slots and the KV cache of $F_k$ are released. With $\hat{x}_k = \pi_B(\hat{S}_k)$, the score of candidate $k$ counts the requests in $E$ that receive their first token on time by the end of the window,
\[
  K_k \triangleq \Big| \{ i \in E \cap \mathcal{C}_{k+1}(\hat{x}_k) : t + k\,T(\mathbf{0}) + \hat T_{k+1}(\hat{x}_k) \le d_i \} \Big|,
\]
where $\hat T_{k+1}$ is the estimated duration for step $k+1$ controlled by the greedy planner under system state $\hat{S}_k$, and $K_0$ is the count $K$ of~(\ref{eq:KM}) for the planner's batch now. A wait pays for its delay, because its batch starts $k\,T(\mathbf{0})$ later.

\subsubsection{Predicting Output Lengths}
\label{sec:rollout-predictor}

In practice the remaining decode output lengths are unknown, so \sys{} replaces $\ell_m$ by a prediction $\hat{\ell}_m$ to estimate $\hat F_k$.  It groups requests into classes by a hash of their first prompt page, which usually holds the system prompt, tool schema or document header. Let $\mathcal{O}_c$ be the output lengths of the completed requests of class $c$. For a decode $m$ of class $c$ that has generated $o_m$ tokens,
\begin{equation}
  \hat{\ell}_m (q,o_m) = \operatorname{Quantile}_q \big\{ v \in \mathcal{O} : v > o_m \big\} - o_m,
  \label{eq:predictor}
\end{equation}
where $\mathcal{O} = \mathcal{O}_c$ if at least $n_c$ completed requests of class $c$ are longer than $o_m$. Otherwise, $\mathcal{O}$ falls back to the output lengths of all completed requests. For example, $\hat{\ell}_m (0.5,o_m)$ is the median remaining length of similar requests generating more than $o_m$ tokens. If no completed request is longer than $o_m$, then $\hat{\ell}_m = \infty$.

\begin{algorithm}[t]
  \caption{Release-aware rollout, one step}
  \label{alg:rollout}
  \small
  \begin{algorithmic}[1]
    \REQUIRE state $S$, planner $\pi_B$, predictor $\hat{\ell}$, waits $\mathcal{H}$, margin $\delta$, gate $n_{\min}$
    \STATE $\hat{x}_0 \gets \pi_B(S)$
    \IF{$\hat{x}_0 = \mathbf{0}$ or $E = \emptyset$ or $|R| < n_{\min}$}
    \STATE \textbf{return} $\hat{x}_0$
    \ENDIF
    \FORALL{$k \in \mathcal{H}$ with $\hat{F}_k \neq \emptyset$}
    \STATE build $\hat{S}_k$ from $\hat{F}_k$, then $\hat{x}_k \gets \pi_B(\hat{S}_k)$ \COMMENT{one greedy step}
    \IF{$K_k \ge K_0 + \delta$}
    \STATE \textbf{return} $\mathbf{0}$ \COMMENT{one decode-only step, go back to line 1}
    \ENDIF
    \ENDFOR
    \STATE \textbf{return} $\hat{x}_0$
  \end{algorithmic}
\end{algorithm}

\subsubsection{Running the Rollout}
\label{sec:rollout-run}

\sys{} runs the rollout once per step. As in Algorithm~\ref{alg:rollout}, it first computes the planner's batch $\hat{x}_0 = \pi_B(S)$ and compares candidates only when there is something to gain, namely when $E \neq \emptyset$, $\hat{x}_0 \neq \mathbf{0}$ and at least $n_{\min}$ decodes are running. With few running decodes and long prompts, a release frees too little KV to admit a waiting request, and waiting only delays it. Otherwise, the rollout builds $\hat{S}_k$ for every wait length $k \in \mathcal{H}$ during which some decode finishes, solves the greedy planner once  and scores the candidate. A wait step during which no decode finishes frees nothing and is skipped. \sys{} chooses the number of decode-only steps as
\begin{equation}
  k^\star = \operatorname*{arg\,max}_{k \in \{0\} \cup \mathcal{H}} \big( K_k - \delta \cdot \mathbf{1}[k > 0] \big),
  \label{eq:rule}
\end{equation}
Following the model predictive control (MPC) framework~\cite{camacho2007mpc}, \sys{} executes only the first step of the selected candidate $k^\star$ (the planner's batch if $k^\star = 0$, and a single decode-only step otherwise) and re-plans at the next step. This receding-horizon strategy corrects for unavoidable prediction errors and incorporates newly observed system state, such as new request arrivals.
Appendix~\ref{app:loop} gives more implementation details.

\section{Implementation and Evaluation}
\label{sec:eval}

\subsection{Methodology}
\label{sec:eval-method}

We implement \sys{} as an SGLang overlay in 4,800 lines of Python.
It replaces next-prefill-batch construction and running-batch updates, without model/kernel changes. Our code is available at \url{https://github.com/Shawnpider/caesura-serving}.

\paragraph{Testbed.}
Our primary experiments serve a 400B-class open-source MoE model with tensor parallelism on two NVIDIA B300 GPUs. The GPU HBM KV cache holds 568,960 tokens in 128-token pages, and a write-through host cache holds 1,707,008 tokens. The engine runs chunked prefill with an 8,192-token step budget, at most 128 running requests, overlap scheduling and mixed batches.

\begin{table}[t]
  \centering\footnotesize
  \caption{Workloads of the primary B300 study. Requests are counted in total, in the measurement window and in the long burst. Prompt and output are mean lengths in tokens.}
  \label{tab:workloads}
  \vskip 0.1in
  \setlength{\tabcolsep}{2.6pt}
  \begin{tabular}{@{}lrrrrrr@{}}
    \toprule
    Workload & Req. & Meas. & Burst & Prompt & Output & Duration \\
    \midrule
    Production & 868 & 607 & 153 & 107,520 & 720 & 31\,min \\
    L-Eval & 804 & 347 & 68 & 8,316 & 21 & 85\,s \\
    Mooncake & 2,119 & 1,620 & 577 & 8,494 & 191 & 15.5\,min \\
    \bottomrule
  \end{tabular}
\end{table}

\begin{figure*}[t]
  \centering
  \includegraphics{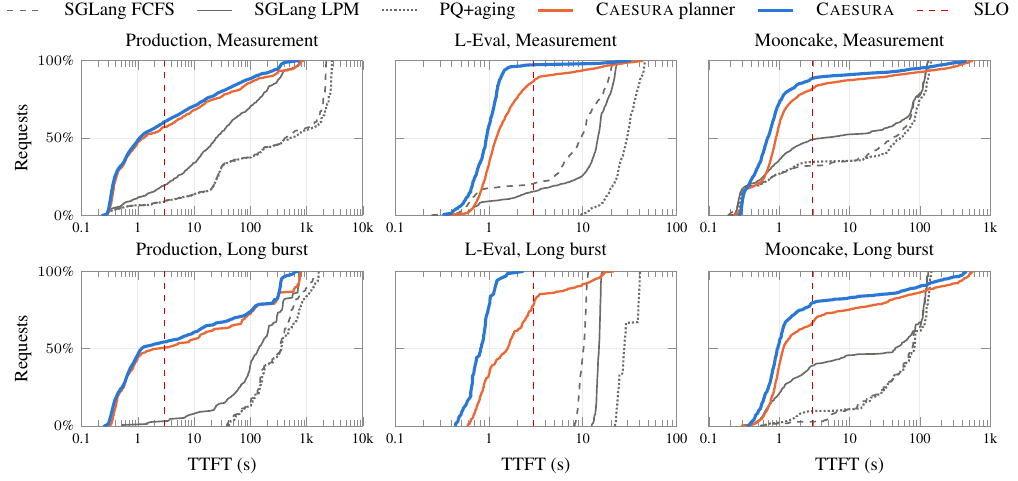}
  \caption{TTFT distributions by workload (columns) and arrival window (rows). The planner shifts most requests below the 3-s SLO, and full \sys{} improves further, most on L-Eval. Appendix Table~\ref{tab:rollout-full} gives the paired planner--\sys{} comparison.}
  \label{fig:cdf}
\end{figure*}

\paragraph{Workloads.}
The primary study replays three workloads that differ in prompt length, output length and prefix reuse.

\begin{itemize}
  \item \textbf{Production traffic} replays whole sessions sampled from a production LLM service in August 2026. Coding assistants and other tool-using agents send over 90\% of its requests, and chat requests without tools make up the rest. Requests reuse long prefixes of earlier requests, so most prompt tokens hit the prefix KV cache.
  \item \textbf{L-Eval}~\cite{leval} is a long-context benchmark of questions on long documents. We replay the questions on 81 documents from 19 of its tasks with the clock compressed 36$\times$. All questions on a document share the document as a common prompt prefix.
  \item \textbf{Mooncake}~\cite{mooncake} is a public trace of the Kimi service. We replay a 30\% sample of the continuation chains in its tool-agent trace, with synthetic tokens that keep the recorded arrival times, lengths and prefix sharing.
\end{itemize}
Every workload has an unscored warm-up, a baseline phase, a short burst at 1.4$\times$ the base rate, a recovery phase, a long burst and two recovery phases. The long burst runs at 3$\times$ the base rate on production traffic and at 5$\times$ on Mooncake. The measurement window includes all phases excluding warm-up.
An example workload is illustrated in Fig.~\ref{fig:motivation}. Table~\ref{tab:workloads} gives the request counts, mean lengths and durations.

\paragraph{Metrics and baselines.}
SLO attainment is the share of requests whose TTFT, including queuing and prefilling time, is at most 3\,s. Table~\ref{tab:main} reports it together with the P50, P90 and P95 TTFT and the prefix-cache hit ratio for the measurement window and for the long burst. We compare against three baselines. SGLang FCFS and SGLang LPM are the in-order schedulers in  Section~\ref{sec:bg}. PQ+aging uses priority queues with aging, motivated by FastServe~\cite{fastserve}. It places each waiting request into one of three priority queues by its estimated prefill time and moves any request that has waited $\ge 5$\,s to the top priority. We evaluate two versions of our method. \sys{} planner runs the greedy planner of Section~\ref{sec:greedy} alone, and \sys{} adds the release-aware rollout of Section~\ref{sec:rollout}.

\paragraph{Simulator.}
We build a discrete-event simulator of one serving instance that reproduces SGLang's admission, page-level GPU/host caching and overlap scheduling. Its design is based on DynoSim~\cite{dynosim}, the simulator of NVIDIA Dynamo. GPU-step and scheduler-CPU costs are calibrated by measurements. The simulator closely matches the GPU runs. On held-out production traffic, its per-request TTFT correlates with the GPU measurements at 0.994--0.999 for the three baselines and at 0.978 for the planner. We use the simulator for the mixed-SLO and ablation experiments and parameter screening. Appendix~\ref{app:simulator} presents its construction and validation.

\subsection{End to End Performance}
\label{sec:eval-e2e}
\label{sec:eval-rollout}

\begin{table*}[t]
  \centering\small
  \caption{TTFT SLO attainment (Att.) and prefix-cache hit ratio (Hit) in percent, and TTFT percentiles in seconds. Hit is the share of prompt tokens served from the GPU or host prefix cache. The planner raises attainment over the best baseline by 33.2--66.2 points in the measurement window and by 28.2--78.4 points in the long burst.}
  \label{tab:main}
  \vskip 0.1in
  \setlength{\tabcolsep}{4.3pt}
  \begin{tabular}{@{}ll rrrrr rrrrr@{}}
    \toprule
    & & \multicolumn{5}{c}{Measurement window} & \multicolumn{5}{c}{Long burst} \\
    \cmidrule(lr){3-7}\cmidrule(l){8-12}
    Workload & Scheduler & Att.$\uparrow$ & P50$\downarrow$ & P90$\downarrow$ & P95$\downarrow$ & Hit & Att.$\uparrow$ & P50$\downarrow$ & P90$\downarrow$ & P95$\downarrow$ & Hit \\
    \midrule
    \multirow{5}{*}{Production} & SGLang FCFS & 9.1 & 431.7 & 2190.1 & 2220.8 & 94.5 & 0.0 & 344.6 & 1098.7 & 1322.1 & 93.9 \\
     & SGLang LPM & 19.4 & 24.5 & 353.4 & 561.5 & 94.5 & 2.6 & 143.1 & 719.4 & 743.0 & 93.2 \\
     & PQ+aging & 8.6 & 547.1 & 2779.4 & 2818.3 & 95.3 & 0.0 & 358.1 & 1376.4 & 1626.4 & 94.7 \\
     & \sys{} planner & 57.0 & 1.29 & 247.6 & 594.6 & 94.2 & 50.3 & 2.54 & 684.9 & 757.8 & 94.3 \\
     & \sys{} & \textbf{60.6} & \textbf{1.08} & \textbf{124.4} & \textbf{316.1} & 94.2 & \textbf{54.4} & \textbf{1.16} & \textbf{341.1} & \textbf{360.8} & 94.3 \\
    \midrule
    \multirow{5}{*}{L-Eval} & SGLang FCFS & 20.5 & 9.49 & 19.2 & 20.2 & 98.7 & 0.0 & 10.2 & 11.1 & 11.2 & 98.7 \\
     & SGLang LPM & 15.4 & 14.5 & 22.0 & 22.6 & 98.7 & 0.0 & 14.9 & 15.6 & 15.8 & 98.7 \\
     & PQ+aging & 0.0 & 29.8 & 42.8 & 45.1 & 98.7 & 0.0 & 27.8 & 40.4 & 40.6 & 98.7 \\
     & \sys{} planner & 86.7 & 1.20 & 3.7 & 13.5 & 94.7 & 78.4 & 1.58 & 8.6 & 13.5 & 98.1 \\
     & \sys{} & \textbf{97.1} & \textbf{0.94} & \textbf{1.37} & \textbf{1.57} & 94.7 & \textbf{100.0} & \textbf{0.83} & \textbf{1.18} & \textbf{1.34} & 98.7 \\
    \midrule
    \multirow{5}{*}{Mooncake} & SGLang FCFS & 32.0 & 41.2 & 118.2 & 125.0 & 47.4 & 2.8 & 78.3 & 124.9 & \textbf{125.8} & 45.3 \\
     & SGLang LPM & 49.0 & 4.22 & 118.9 & 125.2 & 47.8 & 39.0 & 44.6 & 125.6 & 126.7 & 46.0 \\
     & PQ+aging & 34.5 & 52.5 & 132.6 & 138.5 & 49.4 & 9.5 & 83.5 & 138.4 & 139.2 & 48.4 \\
     & \sys{} planner & 82.2 & 0.90 & 35.8 & 241.0 & 50.6 & 67.2 & 1.14 & 192.9 & 425.7 & 49.6 \\
     & \sys{} & \textbf{88.5} & \textbf{0.68} & \textbf{5.14} & \textbf{99.0} & 50.0 & \textbf{79.5} & \textbf{0.95} & \textbf{99.0} & 245.0 & 49.2 \\
    \bottomrule
  \end{tabular}
\end{table*}

In the measurement window, the \sys{} planner meets the 3-s SLO for 1.7--4.2$\times$ more requests than the best baseline on every workload, as Table~\ref{tab:main} and Figure~\ref{fig:cdf} show. Out-of-order serving changes the cache hit ratio by at most 4.3 points against the baselines, so the gains mainly come from which requests \sys{} schedules and when rather than from more cache hits. Each workload highlights a different lever of the planner.

\paragraph{Bypass and preemption remove head-of-line blocking.}
On production traffic, requests wait mostly at admission. Prompts average 107k tokens, and most of their cache hits reside in host memory and must be loaded into HBM. When HBM lacks room for this load, the request at the head of the queue blocks requests behind it. By bypassing such heads and preempting long partial prefills, the planner raises attainment over LPM from 19.4\% to 57.0\% in the measurement window and from 2.6\% to 50.3\% in the long burst.

\paragraph{SLO awareness serves requests that can still meet their deadlines.}
On L-Eval, the bursts build a backlog that the GPU cannot prefill in time. In-order serving drains this backlog from its head, whose requests have already missed their deadlines, so the requests behind them miss as well. LPM keeps this order, because SGLang reverts LPM to arrival order once more than 128 requests wait.  The planner prioritizes the requests that can still meet their deadlines. Attainment rises over FCFS from 20.5\% to 86.7\% and from zero to 78.4\% in the two windows.

\paragraph{Prefix awareness reuses more of each prompt.}
On Mooncake, only about half of the prompt tokens hit the prefix cache, which leaves room for more reuse. Both versions of \sys{} serve a larger share of prompt tokens from the cache than every baseline, namely higher cache hit ratio. The planner weighs each request by its number of uncached tokens and credits the pages reusable by waiting requests that share the same prefix. Under the planner, 65 of the 1,620 measured requests reuse more of their prompts than under LPM, the strongest baseline there. These requests reuse 8.3k tokens on average instead of 0.7k, and fourteen of the 65 meet the SLO. With all levers combined, attainment rises from 49.0\% to 82.2\% and from 39.0\% to 67.2\%. During the long burst, \sys{} defers the long cold prompts that cannot meet the SLO, so its P95 TTFT exceeds that of FCFS and LPM. \looseness=-1

\paragraph{Size-based priority falls back to FCFS under bursts.}
PQ+aging lets short requests overtake long ones, but it moves every request that has waited $\ge 5$\,s to a top queue served in arrival order. During a burst, most requests, especially long ones, wait that long. Moreover, PQ+aging still stops at the first request that does not fit, sticks with a started prefill and sizes each request by its prefix match only at arrival. PQ+aging therefore performs close to FCFS on production traffic and Mooncake, and does not meet the SLO for any L-Eval request.

\paragraph{The rollout helps when decodes release capacity often.}
The rollout adds lookahead for decode releases to the planner. On L-Eval, \sys{} strategically schedules 79 decode-only steps, each of which frees several request slots for one joint prefill. In paired runs, these steps raise attainment over the planner from 82.4\% to 97.1\% in the measurement window and from 58.8\% to 100\% in the long burst. The benefit depends on how many decodes run and how predictable their output lengths are. The gate $n_{\min}$ skips the rollout when few decodes run, and output lengths that are hard to predict make the predicted releases unreliable. The gain therefore shrinks from L-Eval to Mooncake to production traffic, as Table~\ref{tab:main} shows.

\subsection{Differentiated Services with Mixed SLOs}
\label{sec:eval-mixed-slo}

A serving system can host differentiated  services with different priorities, e.g.  different TTFT SLOs. \sys{} is a natural fit for handling mixed SLOs, since its objective function accounts for each request's deadline derived from its own SLO $D_i$. We evaluate the potential differentiated services on production traffic in the simulator. Each session is randomly assigned to a class with a TTFT SLO of 1, 3 or 30\,s with probabilities of 20\%, 60\% and 20\% respectively.

\begin{figure}[t]
  \centering
\iflatexml
  \includegraphics[width=0.7\textwidth]{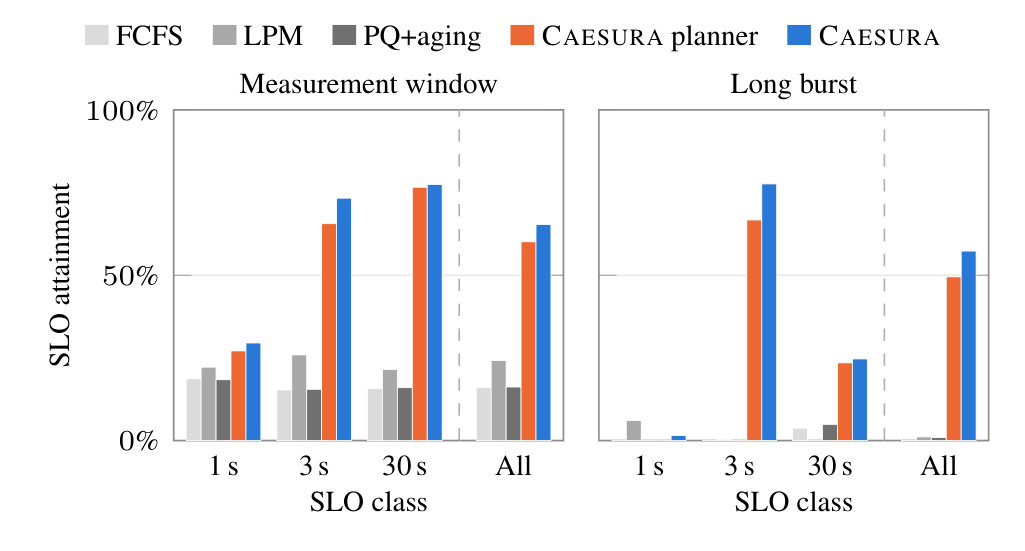}
\else
  \tikzset{bar fcfs/.style={fill=black!14, draw=white, line width=0.2pt}, bar lpm/.style={fill=black!34, draw=white, line width=0.2pt},
    bar pq/.style={fill=black!56, draw=white, line width=0.2pt}, bar planner/.style={fill=xorange, draw=white, line width=0.2pt},
    bar x/.style={fill=xblue, draw=white, line width=0.2pt}}
  {\scriptsize\tikz[baseline=-0.6ex]\fill[black!14] (0,-0.07) rectangle (0.2,0.1);~FCFS\quad
    \tikz[baseline=-0.6ex]\fill[black!34] (0,-0.07) rectangle (0.2,0.1);~LPM\quad
    \tikz[baseline=-0.6ex]\fill[black!56] (0,-0.07) rectangle (0.2,0.1);~PQ+aging\quad
    \tikz[baseline=-0.6ex]\fill[xorange] (0,-0.07) rectangle (0.2,0.1);~\sys{} planner\quad
    \tikz[baseline=-0.6ex]\fill[xblue] (0,-0.07) rectangle (0.2,0.1);~\sys{}}\\[1pt]
  \begin{tikzpicture}
    \begin{groupplot}[
        group style={group size=2 by 1, horizontal sep=0.3cm, y descriptions at=edge left},
        scale only axis, width=3.3cm, height=2.8cm,
        ybar=0pt, /pgf/bar width=3.6pt,
        xmin=0.45, xmax=4.75, xtick={1,2,3,4.2}, xticklabels={1\,s, 3\,s, 30\,s, All},
        ymin=0, ymax=100, ytick={0,50,100}, yticklabel={\pgfmathprintnumber{\tick}\%},
        ymajorgrids, grid style={black!8},
        tick label style={font=\scriptsize}, label style={font=\scriptsize},
        title style={font=\scriptsize, yshift=-1.2ex, text depth=0pt},
        axis line style={black!45}, tick style={black!45}, xtick style={draw=none}, xtick align=inside,
        xlabel={SLO class}, xlabel style={yshift=3pt}, ylabel={SLO attainment}, ylabel style={yshift=-3pt},
      ]
      \nextgroupplot[title={Measurement window}, legend to name=prodslolegend, legend columns=3, legend style={font=\scriptsize, draw=none, column sep=6pt}, legend image code/.code={\draw[#1] (0cm,-0.07cm) rectangle (0.2cm,0.1cm);}]
      \draw[black!30, dashed, line width=0.4pt] (axis cs:3.6,0) -- (axis cs:3.6,100);
      \addplot[bar fcfs] coordinates {(1,18.7) (2,15.3) (3,15.7) (4.2,16.1)};
      \addplot[bar lpm] coordinates {(1,22.2) (2,25.9) (3,21.5) (4.2,24.2)};
      \addplot[bar pq] coordinates {(1,18.4) (2,15.5) (3,16.0) (4.2,16.2)};
      \addplot[bar planner] coordinates {(1,27.1) (2,65.6) (3,76.6) (4.2,60.1)};
      \addplot[bar x] coordinates {(1,29.5) (2,73.3) (3,77.4) (4.2,65.3)};
      \legend{SGLang FCFS, SGLang LPM, PQ+aging, \sys{} planner, \sys{}}
      \nextgroupplot[title={Long burst}]
      \draw[black!30, dashed, line width=0.4pt] (axis cs:3.6,0) -- (axis cs:3.6,100);
      \addplot[bar fcfs] coordinates {(1,0.0) (2,0.0) (3,3.7) (4.2,0.7)};
      \addplot[bar lpm] coordinates {(1,6.1) (2,0.3) (3,0.0) (4.2,1.1)};
      \addplot[bar pq] coordinates {(1,0.0) (2,0.0) (3,4.9) (4.2,0.9)};
      \addplot[bar planner] coordinates {(1,0.0) (2,66.7) (3,23.5) (4.2,49.5)};
      \addplot[bar x] coordinates {(1,1.5) (2,77.6) (3,24.7) (4.2,57.3)};
    \end{groupplot}
  \end{tikzpicture}
\fi
  \caption{SLO attainment per SLO class on production traffic with mixed SLOs. All counts every measured request.}
  \label{fig:mixed-slo}
\end{figure}

Table~\ref{tab:mixed-slo} lists the TTFT percentiles under mixed SLOs, and Figure~\ref{fig:mixed-slo} shows that \sys{} widens its lead under mixed SLOs. Over all classes, it meets 65.3\% of the SLOs in the measurement window and 57.3\% in the long burst, 41.1 and 56.2 points above LPM, the best baseline. The planner alone leads LPM by 35.9 and 48.4 points. The 1-s class reveals a deliberate trade-off. Both versions of \sys{} estimate the duration of each step and serve a request only if  it can still meet its deadline. During the long burst, most 1-s requests cannot finish within 1\,s, so \sys{} allocates the scarce capacity to 3-s requests that have more chances to meet their SLOs.
\begin{table}[t]
  \vspace{9pt}
  \centering\footnotesize
  \caption{SLO attainment (Att.) in percent and TTFT percentiles in seconds on production traffic with the mixed SLOs of Figure~\ref{fig:mixed-slo}. Bold marks the best value in each column.}
  \label{tab:mixed-slo}
  \vskip 0.1in
  \setlength{\tabcolsep}{3.2pt}
  \begin{tabular}{@{}l rrr rrr@{}}
    \toprule
    & \multicolumn{3}{c}{Measurement Window} & \multicolumn{3}{c}{Long Burst} \\
    \cmidrule(lr){2-4}\cmidrule(l){5-7}
    Scheduler & Att.$\uparrow$ & P50$\downarrow$ & P90$\downarrow$ & Att.$\uparrow$ & P50$\downarrow$ & P90$\downarrow$ \\
    \midrule
    SGLang FCFS & 16.1 & 434.2 & 2407.5 & 0.7 & 330.0 & 1117.0 \\
    SGLang LPM & 24.2 & 23.1 & 344.9 & 1.1 & 132.1 & 735.9 \\
    PQ+aging & 16.2 & 344.9 & 1828.7 & 0.9 & 283.7 & 843.8 \\
    \sys{} planner & 60.1 & 1.28 & 211.4 & 49.5 & 4.93 & 646.7 \\
    \sys{} & \textbf{65.3} & \textbf{0.95} & \textbf{137.2} & \textbf{57.3} & \textbf{1.56} & \textbf{405.7} \\
    \bottomrule
  \end{tabular}
\end{table}

\subsection{Mixed-SLO Experiments with Out-of-Order Baselines}
\label{app:ooo}

\begin{table*}[t]
  \centering\footnotesize
  \caption{TTFT SLO attainment (Att.)\ in percent and TTFT percentiles in seconds in the long burst, with the customized SLO of each request set by (\ref{eq:ooo-slo}). Bold marks the best value in each column.}
  \label{tab:ooo}
  \vskip 0.1in
  \setlength{\tabcolsep}{3.4pt}
  \begin{tabular}{@{}l rrrr rrrr rrrr@{}}
    \toprule
    & \multicolumn{4}{c}{Production} & \multicolumn{4}{c}{L-Eval} & \multicolumn{4}{c}{Mooncake} \\
    \cmidrule(lr){2-5}\cmidrule(lr){6-9}\cmidrule(l){10-13}
    Scheduler & Att.$\uparrow$ & P50$\downarrow$ & P90$\downarrow$ & P95$\downarrow$ & Att.$\uparrow$ & P50$\downarrow$ & P90$\downarrow$ & P95$\downarrow$ & Att.$\uparrow$ & P50$\downarrow$ & P90$\downarrow$ & P95$\downarrow$ \\
    \midrule
    FlowPrefill & 43.2 & 9.02 & 957.9 & 988.5 & 95.6 & 1.12 & 3.62 & 4.80 & 70.0 & 1.88 & 138.9 & 381.8 \\
    Niyama & 53.1 & 6.95 & 755.5 & 831.0 & 94.7 & 0.89 & 1.79 & 2.58 & 71.9 & 1.22 & 338.9 & 371.3 \\
    \sys{} & \textbf{57.9} & \textbf{1.48} & \textbf{339.9} & \textbf{389.9} & \textbf{98.6} & \textbf{0.68} & \textbf{1.11} & \textbf{1.37} & \textbf{82.9} & \textbf{0.92} & \textbf{102.6} & \textbf{239.2} \\
    \bottomrule
  \end{tabular}
\end{table*}
\begin{figure*}[t]
  \centering
  \includegraphics{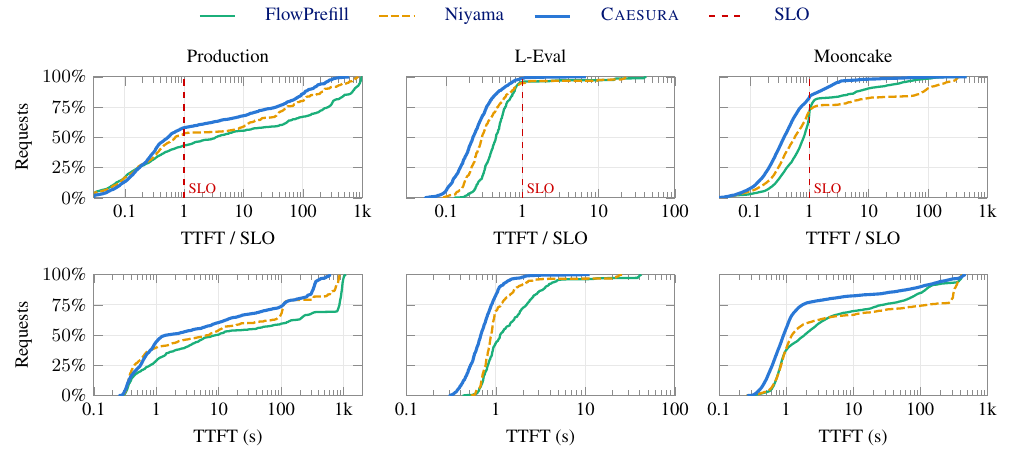}
  \caption{TTFT distributions in the long burst, with customized SLO of each request set by (\ref{eq:ooo-slo}). The top row divides the TTFT of each request by its SLO so that requests to the left of the red line meet their SLOs, and the bottom row shows the TTFT in seconds.}
  \label{fig:ooo-cdf}
\end{figure*}
We also compare \sys{} with two out-of-order SLO-aware schedulers, FlowPrefill~\cite{flowprefill} and Niyama~\cite{niyama}. At the start $t_j$ of a step, FlowPrefill predicts the prefill time $\hat{p}_i$ of each request from its prompt length and calls the request late if $t_j + \hat{p}_i > d_i$. FlowPrefill serves the requests that are not late in increasing order of $d_i$. The late ones are only served after the on-time ones, in decreasing order of $d_i$. Niyama serves the requests in increasing order of $d_i + \alpha \ell_i$, where $\ell_i$ counts the prompt tokens left to prefill and $\alpha$ is chosen by the authors as 8\,ms per token. With prompts of thousands of tokens, $\alpha \ell_i$ amounts to tens of seconds, so this order is dominated by the remaining prompt length more than the deadline. Niyama relegates a request once it has missed or will miss its deadline in the current step, and serves it only with the room that the others leave. We port these ordering rules to the simulator and run them with the KV cache, step budget and step-time model of \sys{}, pooling 15 seeds per workload.

To compare with these SLO-aware schedulers more strictly, we give every request its own SLO, rather than one SLO for all requests as in Table~\ref{tab:main} or one per class as in Section~\ref{sec:eval-mixed-slo}. We assume that the waiting time a user tolerates grows with the length of new input prompt of a request. A follow-up question or a tool result should then be answered quickly, whereas a new document or a new session can wait longer. Specifically, the SLO of request $i$ is
\begin{equation}
  D_i = \max\left(1\,\mathrm{s},\ 3\,\mathrm{s}\cdot\frac{n_i}{\tilde{n}}\right),
  \label{eq:ooo-slo}
\end{equation}
where $n_i$ counts the new tokens of request $i$, namely its prompt tokens beyond the longest prefix that it shares with an earlier request, and $\tilde{n}$ is the median of $n_i$ in the workload. The median request thus keeps the 3-s SLO of the main experiments. At the 90th percentile, the SLO reaches 16.2\,s on production traffic, 4.9\,s on L-Eval and 48.5\,s on Mooncake. The rule depends only on the trace, so all three schedulers see the same deadlines.

Table~\ref{tab:ooo} shows that \sys{} meets the most SLOs in the long burst of every workload and has the lowest P50, P90 and P95 TTFT in every column. Figure~\ref{fig:ooo-cdf} plots the TTFT distributions behind Table~\ref{tab:ooo}. The two baselines order requests only by deadline and prompt length, whereas \sys{} accounts for three more factors. First, \sys{} is cache-aware. As mentioned in Section~\ref{sec:eval-e2e}, \sys{} accounts for the prefix cache both before and after a step, sizing each request by its uncached tokens and crediting the computed pages that can benefit the waiting requests. However, both baselines are cache-unaware. The tightest SLOs fall on requests that mostly reuse earlier prompts. As a result, among the requests with an SLO of at most 2\,s, \sys{} meets 45.9\%, 95.6\% and 90.4\% on production traffic, L-Eval and Mooncake, whereas the better of the two baselines meets 39.5\%, 93.3\% and 75.7\%. Second, the planner of \sys{} has more freedom in choosing requests and chunk size, since they are modeled explicitly. Both baselines instead fill each step in their fixed order and admit a request only when its whole uncached prompt fits. Third, \sys{} still serves late requests when capacity allows, whereas both baselines defer them behind all the others. The deferred requests wait long, so the P90 TTFT of the baselines is 2.2 to 2.8 times that of \sys{} on production traffic and 1.4 to 3.3 times on Mooncake. Even with deadlines that both baselines are built to use, \sys{} keeps its lead.

\subsection{Control Ablation}
\label{sec:eval-ablation}

\begin{figure}[t]
  \centering
\iflatexml
  \includegraphics[width=0.7\textwidth]{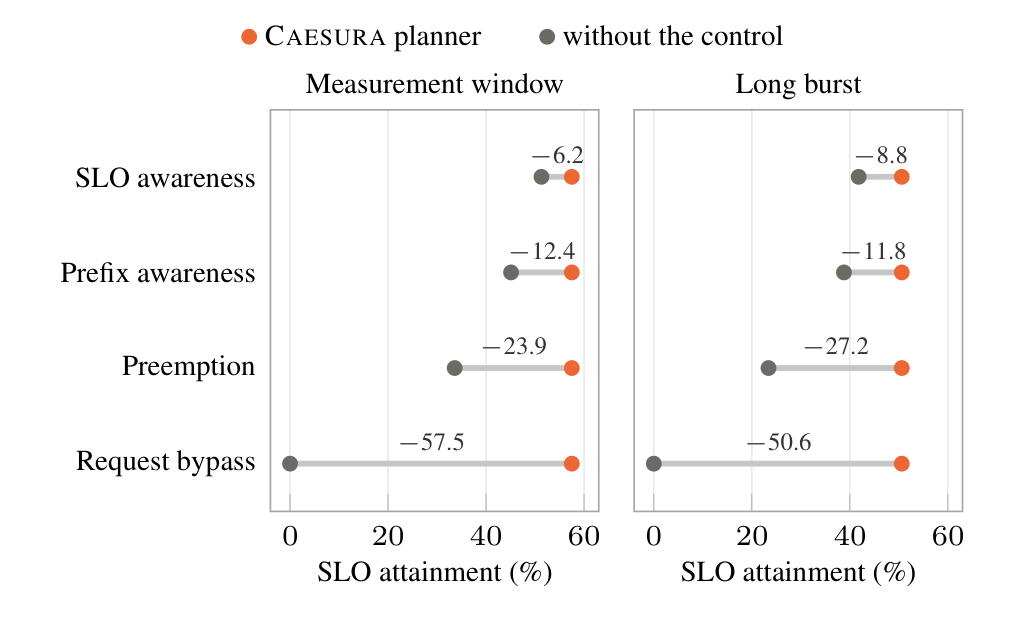}
\else
  {\scriptsize\tikz[baseline=-0.6ex]\fill[xorange] (0,0) circle (1.9pt);~\sys{} planner\qquad
    \tikz[baseline=-0.6ex]\fill[xgrey] (0,0) circle (1.9pt);~without the control}\\[1pt]
  \begin{tikzpicture}[
      pair/.style={black!22, line width=1.4pt},
      lbl/.style={font=\fontsize{6}{7}\selectfont, text=black!80, inner sep=1.2pt},
    ]
    \newcommand{\droprow}[4]{%
      \draw[pair] (axis cs:#2,#3) -- node[lbl, above, yshift=0.6pt] {$-$#4} (axis cs:#1,#3);
      \fill[xgrey] (axis cs:#2,#3) circle (1.9pt);
      \fill[xorange] (axis cs:#1,#3) circle (1.9pt);}
    \begin{groupplot}[
        group style={group size=2 by 1, horizontal sep=0.3cm, y descriptions at=edge left},
        scale only axis, width=2.78cm, height=3.4cm,
        xmin=-4, xmax=63, xtick={0,20,40,60},
        ymin=0.5, ymax=4.7, ytick={1,2,3,4},
        yticklabels={Request bypass, Preemption, Prefix awareness, SLO awareness},
        tick label style={font=\scriptsize}, label style={font=\scriptsize},
        title style={font=\scriptsize, yshift=-1.2ex, text depth=0pt},
        xlabel={SLO attainment (\%)}, xlabel style={yshift=3pt},
        xmajorgrids, grid style={black!8},
        axis line style={black!35}, tick style={black!35}, ytick style={draw=none},
        xtick pos=bottom, clip=false,
      ]
      \nextgroupplot[title={Measurement window}]
      \droprow{57.5}{51.3}{4}{6.2}
      \droprow{57.5}{45.1}{3}{12.4}
      \droprow{57.5}{33.6}{2}{23.9}
      \droprow{57.5}{0.0}{1}{57.5}
      \nextgroupplot[title={Long burst}]
      \droprow{50.6}{41.8}{4}{8.8}
      \droprow{50.6}{38.8}{3}{11.8}
      \droprow{50.6}{23.4}{2}{27.2}
      \droprow{50.6}{0.0}{1}{50.6}
    \end{groupplot}
  \end{tikzpicture}
\fi
  \caption{SLO attainment of the planner with one scheduling control removed, on production traffic in simulation, averaged over five timing seeds. Labels give the loss in points.}
  \label{fig:ablation}
\end{figure}

\sys{} employs four major control levers,
{\it Request Bypass}, {\it Prefill Preemption}, {\it SLO Awareness} and {\it Prefix Awareness}. We conduct a {\it leave-one-out} ablation study by removing one control at a time from the planner on production traffic in simulation.
Without \textit{bypass}, the planner admits requests in arrival order and stops at the first one that does not fit. It thus behaves like FCFS but still pays the scheduling overhead of the planner at every step. Without \textit{preemption}, the planner still chooses which requests to start, but each started prefill continues with its largest possible chunk until it completes. The \textit{SLO-unaware} variant maximizes prefill throughput instead. It weighs each request by the tokens it must prefill and ignores deadlines. The \textit{prefix-unaware} variant scores each request as if none of its prompt were cached. It also gives no credit for the pages that a step publishes for waiting requests with the same prefix.

As illustrated in Figure~\ref{fig:ablation}, \textit{bypass} matters the most. Without it, feasible work waits behind a head request that does not fit, and no request meets the SLO in either window. \textit{Prefill preemption} removes the blocking at the chunk level. A planner that must finish every started prefill lets a long prompt hold the token budget of each step, and attainment falls by 23.9 points in the measurement window and 27.2 points in the long burst. The other two controls shape the score of the planner and matter less, because they only rank the requests that fit. \textit{Prefix awareness} weighs each request by its uncached work. On production traffic, repeated long prefixes keep this work far below the prompt length, and prefix awareness contributes about 12 points. \textit{SLO awareness} adds 6.2 points in the measurement window and 8.8 points in the long burst, where capacity spent on requests that have already missed their deadlines yields no on-time first token.

\subsection{Scheduling Overhead}
\label{sec:eval-overhead}
\label{sec:impl-cheap}

Any planning time beyond the GPU step in flight idles the GPU, so \sys{} keeps planning short and hides it behind that step. The search itself costs little. The rest goes to cross-rank exchange, the snapshot with its prefix matching, the engine's own bookkeeping and the staging of loads from host memory. Accordingly, we make the following optimizations. The \textit{decode-only certificate} skips the search in decode-only steps, which are common during bursts. In the other steps, a \textit{bounded search} stays within the solving budget yet reaches the per-step optimum in 99.6\% of the simulated steps. The \textit{numeric exchange} sends fixed-size numeric collectives across ranks instead of pickled objects and saves about 10\,ms of CPU per mixed step. The \textit{one-step lag} hides the remaining work by planning on the state of the previous step while the GPU runs the current one. The certificate and the one-step lag matter the most, as Table~\ref{tab:overhead-run} shows. With \sys{}, the GPU idles for an estimated 5.0\% of the production run, close to 4.7\% under native SGLang methods. These estimates replay the production GPU run of the planner with fixed decisions, and Appendix Table~\ref{tab:overhead-step} breaks them down per step.

\begin{table}[t]
\centering\small
\caption{Share of the run during which the GPU is idle, on production traffic.}
\label{tab:overhead-run}
\vskip 0.1in
\begin{tabular}{@{}lc@{}}
\toprule
Scheduler & GPU idle \\
\midrule
\sys{}, all optimizations & 5.0\% \\
\quad without numeric exchange, measured & 8.1\% \\
\quad exact search instead of bounded search & $\ge$ 21.5\% \\
\quad without one-step lag & 30.3\% \\
\quad without certificate & 32.9\% \\
\quad without certificate, exchange and lag & 52.1\% \\
\midrule
SGLang LPM & 4.7\% \\
\bottomrule
\end{tabular}
\end{table}

\subsection{Experiments on Qwen}
\label{sec:eval-qwen}

\begin{figure*}[t]
  \centering
  \includegraphics{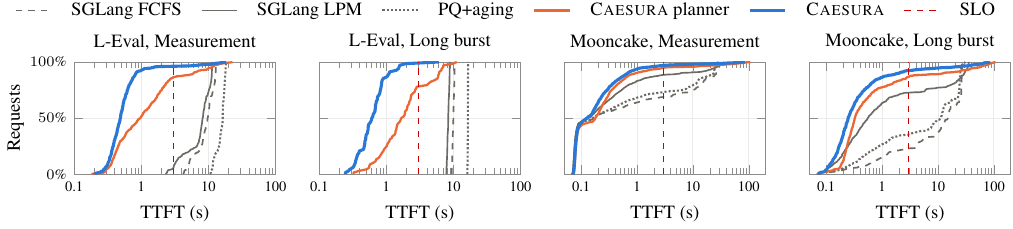}
  \caption{TTFT distributions of Qwen3-30B-A3B on two H200 GPUs and the 3-s SLO in red.}
  \label{fig:qwen3}
\end{figure*}
\sys{} also applies to smaller models. We serve Qwen3-30B-A3B~\cite{qwen3}, a MoE  model with 3B active parameters, on two NVIDIA H200 GPUs with the same resource limits as the primary study. Figure~\ref{fig:qwen3} shows the results for the L-Eval and Mooncake datasets, and the results mirror those on the 400B-class model. On L-Eval, the in-order baselines leave almost every request past the SLO, while the planner serves most requests on time. The rollout helps most on this workload and brings \sys{} above 95\% attainment in both windows. On Mooncake, LPM already meets the SLO for most requests on the smaller model. \sys{} still gains where the load peaks and raises attainment in the long burst from 72.6\% to 92.2\%.

\section{Related Work}
\label{sec:related}

\paragraph{LLM Serving Systems and Caching.}
Orca~\cite{orca} introduced iteration-level scheduling, vLLM~\cite{vllm} pages the KV cache, and Sarathi-Serve~\cite{sarathi} chunks prefills. SGLang~\cite{sglang} caches prefixes in a radix tree and orders its queue by the longest prefix match, which k-LPM~\cite{klpm} interleaves with arrival order. Preble~\cite{preble} and a follow-up~\cite{prefixoutlen} balance prefix reuse against load across GPUs, and DistServe~\cite{distserve}, Splitwise~\cite{splitwise} and Mooncake~\cite{mooncake} disaggregate prefill and decode. \sys{} acts within a compatible mixed prefill/decode instance and complements request routing and instance placement.

\paragraph{Preemption, Size and SLO awareness.}
FastServe~\cite{fastserve} and FlowPrefill~\cite{flowprefill} preempt at token or operator granularity. Learning-to-rank~\cite{ltr}, Beyond Prediction~\cite{beyondprediction} and PLA-Serve~\cite{plaserve} favor short requests. QLM~\cite{qlm}, Kairos~\cite{kairos}, Ascendra~\cite{ascendra}, Niyama~\cite{niyama} and Cascade~\cite{cascade} order or size work by waiting time, urgency or slack, and SuperInfer~\cite{superinfer} rotates requests through host memory. \sys{} focuses on page-level prefill decisions that jointly account for TTFT deadlines, KV fit and prefix reuse.

\paragraph{Admission and Lookahead.}
Past-Future~\cite{pastfuture} and MC-SF~\cite{mcsf} use predicted output lengths to keep batches memory-feasible.  WAIT~\cite{wait} and Staggered Batch Scheduling~\cite{sbs} hold requests to form better batches. \sys{} instead strategically waits when predicted releases let more requests meet their SLOs. It truncates the rollout to one planner solve per candidate so that the lookahead stays off the critical path.\looseness=-1

\section{Conclusion \& Future Work}
\label{sec:conclusion}
\sys{} addresses TTFT SLO attainment under bursty long-context traffic with a principled approach: it models the spatial and temporal couplings of prefill scheduling as a multi-step optimal control problem. A greedy planner and a release-aware rollout approximately solve the resulting dynamic program, reaching near-optimal per-step decisions with a control overhead low enough for online serving. We implement \sys{} in SGLang and demonstrate large gains in SLO attainment on a frontier MoE model, B300 GPUs and production traffic. The gains are consistent across models and hardware in extensive testbed experiments and calibrated simulations. Rollout strategies tailored to each SLO class could further improve differentiated serving. On traffic with low prefix-cache hit ratios, such as Mooncake, default LRU eviction becomes a bottleneck, which calls for managing the KV cache jointly with prefill scheduling. Finally, we plan to extend \sys{} to prefill–decode (PD) disaggregated systems, where prefill instances face the same scheduling problem without decodes competing in the batch.

\pagebreak
{\raggedright
  \bibliography{refs}
  \bibliographystyle{mlsys2025}
}

\section{AI Usage Disclosure}
We used AI assistants, namely Anthropic's Claude models, in this work. They helped write code for the simulator, the scheduler overlay and the experiment and plotting scripts, and they helped polish the text. The authors reviewed this code and text and take full responsibility for the paper.

\clearpage
\appendix

\setcounter{topnumber}{4}
\setcounter{bottomnumber}{3}
\setcounter{totalnumber}{6}
\setcounter{dbltopnumber}{4}
\renewcommand{\topfraction}{0.95}
\renewcommand{\bottomfraction}{0.95}
\renewcommand{\textfraction}{0.05}
\renewcommand{\floatpagefraction}{0.75}
\renewcommand{\dbltopfraction}{0.95}
\renewcommand{\dblfloatpagefraction}{0.75}
\makeatletter
\setlength{\@fptop}{0pt}
\setlength{\@fpsep}{12pt}
\setlength{\@fpbot}{0pt plus 1fil}
\setlength{\@dblfptop}{0pt}
\setlength{\@dblfpsep}{12pt}
\setlength{\@dblfpbot}{0pt plus 1fil}
\makeatother

\input{full_scheduling_formulation}

\section{Model Details}
\label{app:model}

Section~\ref{sec:model} models the engine through a few functions, such as the step time $T$, the KV demand $\KV$, the decode reserve $\rho$ and the cache update $\LRU$. This appendix gives the exact form of each function as \sys{} implements it and the remaining work that $\Phi$ uses.  Table~\ref{tab:notation} lists the notations used. The functions share a few quantities. For request $i$, let $g_i$ and $h_i$ be the lengths of the prefixes cached on the GPU and reusable from host memory, so that $\Hit(i, \mathcal{K}) = g_i + h_i$. A host prefix too short to be worth loading is recomputed rather than loaded. For decode $m$, $\bar{O}_m$ is the output cap that its request sets. We write $\lceil z \rceil_b = b \lceil z/b \rceil$ for $z$ rounded up to whole pages.

\begin{table}[!htbp]
  \centering\footnotesize
  \caption{Notations of the scheduling model. KV space is counted in tokens.}
  \label{tab:notation}
  \vskip 0.05in
  \begin{tabular}{@{}l@{\hspace{0.8em}}p{0.62\columnwidth}@{}}
    \toprule
    Symbol & Meaning \\
    \midrule
    $j,\ t_j$ & step index, start time of step $j$ \\
    $t,\ t_0$ & time of the planner snapshot, start time of the planned step \\
    $W_j,\ R_j$ & waiting requests, running decodes at $t_j$ \\
    $a_i,\ L_i,\ d_i$ & arrival, prompt length and deadline $a_i + D_i$ of request $i$ \\
    $\mathcal{K}_j$ & contents of the prefix cache at $t_j$ \\
    $\Hit(i, \mathcal{K})$ & longest prefix of $i$'s prompt held in $\mathcal{K}$ \\
    $g_i,\ h_i$ & prefix of $i$ cached on the GPU, prefix of $i$ reusable from host memory \\
    $u_i$ & prompt tokens left to compute, initialized as $L_i - \Hit(i, \mathcal{K}_j)$ \\
    $r_i(x),\ r'_i(x)$ & prompt tokens of $i$ not yet on the GPU before and after schedule $x$ \\
    $\LRU(\mathcal{K}, x)$ & cache after a step that executes $x$ \\
    $\Pi(x)$ & full prompt pages that a step publishes under $x$ \\
    $x_j = (x_{j,i})_{i \in W_j}$ & decision, the prompt tokens of $i$ computed in step $j$ \\
    $\mathcal{P}(x),\ \mathcal{C}(x)$ & requests that $x$ selects, requests it completes \\
    $T_j(x)$ & predicted duration of step $j$ under decision $x$ \\
    $\KV_j(x)$ & KV space that $x$ needs in step $j$ \\
    $A_j,\ \rho(R_j)$ & free or evictable KV, reserve for the running decodes \\
    $B,\ N$ & token budget and request limit of one step \\
    $T_{\max}$ & modeled step-duration cap \\
    $D,\ b$ & TTFT SLO, KV page size \\
    $S_j,\ \mathcal{X}(S_j)$ & state at $t_j$, decisions that satisfy (\ref{eq:P-chunk})--(\ref{eq:P-kv})\\
    $\pi$ & policy, which maps a state to a decision \\
    $c(S, x)$ & cost of a step, the requests whose deadline passes \\
    $o_m,\ O_m,\ \bar{O}_m$ & tokens that decode $m$ has generated, its output length, its output cap \\
    $\mathcal{V}_j,\ \mathcal{F}_j,\ \mathcal{G}_j$ & arrivals, finishing decodes, requests ending with their first token \\
    $f(S, x, \omega)$ & next state after decision $x$ and outcome $\omega = (\mathcal{V}, \mathcal{F}, \mathcal{G})$ \\
    $J^*(S)$ & minimum expected number of misses from $S$ \\
    \bottomrule
  \end{tabular}
\end{table}

\paragraph{Step time.}
The duration of a step decides which deadlines the step meets in~(\ref{eq:KM}). For a step with prefill work $x$, \sys{} predicts its duration as
\begin{equation}
  \begin{aligned}
    T(x) = \max\big\{ & s\,(\beta_0 + \beta_1 X + \beta_2 Y),\ \tau_d\, \mathbf{1}[R \neq \emptyset] \big\}\\
    & + \beta_h Z + \beta_l,
  \end{aligned}
  \label{eq:steptime}
\end{equation}
with $X = \sum_i x_i$ prompt tokens, attention work $Y = \sum_i x_i \big( g_i + h_i + \tfrac{x_i + 1}{2} \big)$ and host loads $Z = \sum_{i \in \mathcal{P}(x)} h_i$. The attention work $Y$ counts token pairs, because the $k$-th new token of $i$ attends to $g_i + h_i + k$ tokens. The coefficient $\beta_0$ is the fixed cost of a step with prefill work, and $\beta_1$, $\beta_2$ and $\beta_h$ are the costs per prompt token, per token pair and per host-loaded token. The scale $s$ corrects the compute time, and $\beta_l$ is the launch cost of a step. The running decodes share the step, so a step with decodes lasts at least the decode-only step time $\tau_d$, and a decode-only step takes $T(\mathbf{0}) = \tau_d + \beta_l$. The coefficients $\beta_\bullet$ come from profiling, and $s$ and $\tau_d$ track measured step times online.

With overlap scheduling, the CPU plans a step while the GPU still runs the previous one. The planner reads the state at a time $t$, and the planned step starts at a later time $t_0$, after the step in flight and the planning. \sys{} estimates $t_0$ as $t$ plus the planning time spent so far, the predicted remaining time of the step in flight and a moving average of the search time. \sys{} therefore checks the deadlines in~(\ref{eq:KM}) against $t_0 + T(x)$ instead of $t + T(x)$.

\paragraph{KV demand.}
Constraint~(\ref{eq:P-kv}) admits a batch only if its KV demand fits in the KV left after the decode reserve. The KV demand of a decision is
\begin{equation}
  \KV(x) = \!\!\sum_{i \in \mathcal{P}(x)}\!\! \big( \lceil x_i \rceil_b + h_i + b \big) + \!\!\sum_{i \in \mathcal{C}(x)}\!\! G_i + \!\!\sum_{v \in \Lambda(x)}\!\! c_v.
  \label{eq:kv}
\end{equation}
The first sum covers the selected requests. Each needs its new pages $\lceil x_i \rceil_b$, its host prefix $h_i$ copied to the GPU and one page $b$ of headroom. The second sum covers the requests that complete their prefills and start decoding. Each also needs room for its output, $G_i = \lceil \min(\bar{O}_i, \bar{c}) \rceil_b + b$, where $\bar{c}$ is the engine's clip on output-length estimates. The third sum covers the cached prefixes that the step pins, because pinned prefixes can no longer be evicted to make room. Here $\Lambda(x)$ is the set of evictable cache nodes on the matched prefixes of the selected requests, and $c_v$ is the size of node $v$. Each node is charged once, however many selected requests share it.

\paragraph{Reserve and capacity.}
The running decodes keep growing their KV, so a prefill must leave room for them. The reserve for the running decodes is
\begin{equation}
  \begin{aligned}
    \rho(R) = \max\Big\{ & \Big\lceil \eta \textstyle\sum_{m \in R} \min\{ (\bar{O}_m - o_m)^+,\ \bar{c} \} \Big\rceil + |R|,\\
    & \nu + 2b\,|R| \Big\}.
  \end{aligned}
  \label{eq:reserve}
\end{equation}
The first term is the engine's own admission estimate. For decode $m$, $(\bar{O}_m - o_m)^+$ is the output that its cap still allows, $\eta$ is the engine's running estimate of the fraction of this output that decodes use, and $|R|$ adds one token per decode for the current step. The second term is a floor. Here $\nu$ is the KV the decodes need for their next token, namely one page for each decode whose last page is full. The term $2b\,|R|$ keeps two more pages per decode, because overlap scheduling has two steps in flight. The capacity $A$ counts the free KV tokens and the tokens held by cache nodes that no request references. Constraint~(\ref{eq:P-kv}) then requires $\KV(x) < \max\{0, A - \rho(R)\}$ for every nonempty prefill. A decode-only step admits no prefill, so it skips this check and relies on the engine's own decode-headroom and retraction checks.

\paragraph{Limits.}
The implementation refines the limits~(\ref{eq:P-tok}) and~(\ref{eq:P-batch}) in two ways. First, the token budget counts page-rounded chunks. With one token for each running decode, the chunks must satisfy $\sum_{i \in W} \lceil x_i \rceil_b \le B - |R|$. Second, with overlap scheduling, the last chunk of a partially prefilled request can still be in flight when the planner decides. Such a request keeps its request slot.

\paragraph{Cache update.}
The cache update $\LRU(\mathcal{K}, x)$ of~(\ref{eq:P-cache}) adds the pages that a step computes and evicts pages when memory runs out. After the step, the first $g_i + h_i + x_i$ tokens of each selected request $i$ are on the GPU, so the step publishes the full prompt pages $\Pi(x) = \bigcup_{i \in \mathcal{P}(x)} \{ v_{i,r} : r \le \lfloor (g_i + h_i + x_i)/b \rfloor \}$, where $v_{i,r}$ is the $r$-th page of $i$'s prompt. The engine copies each new page to host memory as well. When the free KV cannot hold the step, the engine evicts GPU pages in least-recently-used order, where a page is used when a request matches or computes it. Only pages that no running or scheduled request references are evictable, and eviction removes the last pages of a cached prefix first. An evicted page remains in host memory, so a later request can load it back. When host memory runs out, the engine drops the least recently used pages that only host memory holds. The last prompt token is always recomputed, which caps every match at $b \lfloor (L_i - 1)/b \rfloor$.

\paragraph{Remaining work in $\Phi$.}
As mentioned in Section~\ref{sec:sched-problem}, $\Phi$ tracks the prompt tokens of each waiting request $i$ that are not yet on the GPU. These are $r_i = \max(1, L_i - g_i)$ before the step and $r'_i(x) = \max(1, L_i - g'_i(x))$ after it, where $g'_i(x)$ is the GPU prefix of $i$ after the step. Host-cached tokens count as remaining, because they still need loading. A request that the step completes has $r'_i(x) = 0$, and $\Phi(x) = 0$ when $W = \emptyset$. The GPU prefix after the step is the longer of two prefixes,
\begin{equation}
  \begin{aligned}
    g'_i(x) = \max\Big\{ & g_i + \mathbf{1}[i \in \mathcal{P}(x)]\,(h_i + x_i),\\
    & \min\big( b\,\mu_i(\Pi(x)),\ b\lfloor (L_i - 1)/b \rfloor \big) \Big\}.
  \end{aligned}
  \label{eq:progress}
\end{equation}
The first prefix comes from $i$ itself. If the step selects $i$, the step loads the host prefix of $i$ and computes $x_i$ more tokens, so the prefix grows to $g_i + h_i + x_i$. Otherwise, the prefix stays at $g_i$. The second prefix comes from the pages that the step publishes, which include pages that other selected requests compute for a prompt prefix they share with $i$. Here $\mu_i(\Pi(x))$ counts the published pages that $i$ can match, from the first page of its prompt up to the first page missing from $\Pi(x)$. These pages cover $b\,\mu_i(\Pi(x))$ tokens. Since $i$ must compute its last prompt token itself, it can reuse at most $b\lfloor (L_i - 1)/b \rfloor$ tokens, namely the full pages before the page that holds this token. The planner counts only the pages that a step publishes and does not predict its evictions. For the weights, a late request $i \notin E$ enters $\Phi$ with the weight $w_i = 1/D$ of a new arrival, so the planner still serves it when capacity allows.

\section{Solution Details}
\label{app:loop}

This appendix gives the details of the two stages that approximately solve the Bellman equation~(\ref{eq:bellman}), namely the greedy planner and the release-aware rollout, and the corresponding scheduling optimizations.

\subsection{Greedy Planner}
\label{app:greedy}

As mentioned in Section~\ref{sec:sched-solve}, the planner solves the per-step problem~(\ref{eq:P}) with the search of Algorithm~\ref{alg:planner}.

\paragraph{Decode-only certificate.}
The certificate checks only~(\ref{eq:P-tok}), (\ref{eq:P-batch}) and~(\ref{eq:P-kv}), whose left-hand sides never decrease when a request is added or its chunk grows. If no request satisfies them alone with its smallest chunk $\min(b, u_i)$, then a decode step is the only feasible decision.

\paragraph{Certificate reuse.}
\sys{} reuses a decode-only certificate only when the state it depends on is unchanged and the resource bounds are the same or tighter. Otherwise it invalidates or revalidates the certificate.

\paragraph{Greedy fills.}
A greedy fill scans the waiting requests in a fixed order. For each request, it tries a few chunks in turn and keeps the first that leaves the batch within~(\ref{eq:P-tok})--(\ref{eq:P-kv}). A request without such a chunk stays out of the batch, so the requests behind it can still enter. The fill stops when the token budget, the KV or the request slots run out, or after 16 new feasibility checks. No single order suits every state, so the planner fills the waiting set in four orders. The first order ranks requests by $w_i / r_i$, which is proportional to the drop in $\Phi(x)$ per computed token. This order favors urgent requests with short remaining prompts. The second order sorts by $u_i$ and moves the requests whose whole remainder fits in the step to the front, which favors completions. The third order puts the oldest requests first, which under one SLO for all requests is earliest deadline first. The fourth order puts first the requests whose next page to compute is shared by the most waiting requests, so that one computed page shortens many prompts. Each order is filled in two chunk modes. The first mode tries the whole remainder $u_i$, the largest page multiple that fits, half of it and one page, in this order. The second mode tries only $u_i$ and then one page, which favors completions and gives the other requests one page each.

\paragraph{Local moves and budget.}
Around the best candidate, the planner then tries up to 14 local moves. Most moves bring in a request from a short list of 16 requests. The list mixes the shortest, the oldest, the most urgent and the most shared requests with a set that rotates every step. Such a move adds one page of a listed request, completes the request while cutting the largest selected chunk to one page, or drops the largest selected chunk and gives the request the largest chunk that fits. The other moves double the chunk of a selected request or complete that request. Every candidate is scored exactly by~(\ref{eq:P}). The search stops after 24 scored candidates, 128 feasibility checks or 100\,ms, and the planner returns the best feasible candidate.

\subsection{Release-Aware Rollout}
\label{app:rollout}

\paragraph{Predicted state.}
The state $\hat{S}_k$ of~(\ref{eq:predicted}) is a schematic snapshot of the planner's resources rather than the full stochastic state. It advances the waiting ages, credits the released request slots and committed KV, and reduces the decode count and context. The current reserve, token budget, prefix cache, timing scales and completed-length history remain fixed, and no arrivals or future observations are synthesized.

\subsection{Reducing Scheduling Overhead}
\label{app:cheap}

To keep the GPU busy, \sys{} must finish planning a step before the GPU step in flight ends. Besides the search, planning takes a snapshot of the waiting queue with its prefix matches and exchanges state between the two tensor-parallel ranks. The engine also does its own bookkeeping and stages loads from host memory. \sys{} therefore uses four optimizations that shorten this work or hide it behind the step in flight. The decode-only certificate and the bounded search shorten the search. The numeric exchange shortens the exchange between ranks, and the one-step lag hides the remaining work.

\paragraph{Decode-only certificate.}
As mentioned in Section~\ref{sec:sched-solve}, the decode-only certificate skips the search when no waiting request fits with its smallest chunk. During a burst, running decodes keep the KV cache full, so this case lasts for many consecutive steps. Proving the certificate anew at every step would take a snapshot of the whole waiting queue, whose cost grows with the queue length. \sys{} therefore reuses a certificate across steps. When a certificate holds, \sys{} records the tokens, KV and request slot that the smallest chunk of each waiting request needs. At the next step, the reuse check runs before any snapshot. The certificate still holds if the waiting queue, its cached prefixes and the running decodes are unchanged. The reuse also requires that no recorded demand fits the current free resources. Both ranks confirm the reuse in one collective, and the step skips the snapshot and the search. A run of decode-only steps during a burst thus costs little planning time.

\paragraph{Bounded search.}
As mentioned in Section~\ref{sec:sched-solve}, the planner searches heuristically under a fixed solving budget whenever some prefill fits. The budget counts the batches that the planner scores by~(\ref{eq:P}) or checks for feasibility, and a time limit of 100\,ms only guards against slow searches. When few requests fit, different greedy fills and local moves often arrive at the same batch, and scoring it again would waste the budget. The planner therefore caches the feasibility and the score of every batch it has evaluated. A repeated batch then costs one lookup and does not count toward the budget. Each search thus scores at most 24 distinct batches, whereas an exact search would score exponentially many.

\paragraph{Numeric exchange.}
With tensor parallelism, each GPU runs its own scheduler process, or rank. Rank~0 plans the batch that both ranks run, so the plan must fit the state of both GPUs. Before planning, the ranks agree on the free resources and check that they see the same waiting and running requests. They also merge the prefix pages that each rank has locked against eviction, so that the KV constraint~(\ref{eq:P-kv}) holds on both GPUs. After planning, they confirm that every scheduled request matches the same cached prefix on both GPUs. Exchanging the locked pages and the matched prefixes as pickled Python objects is simple but slow, and agreeing on the resources takes two or three more all-reduces. \sys{} therefore packs each exchange into one all-gather of a short integer vector. These vectors carry the free resources as integers and the requests, locked pages and matched prefixes as hashes. The plan then uses the minimum of each resource over the two ranks, and the ranks fall back to the full sets of locked pages only when their hashes differ. Each exchange thus costs one small collective in the common case.

\paragraph{One-step lag.}
SGLang hides its own scheduling time with \textit{overlap scheduling}, which prepares the next step on the CPU while the GPU runs the current one. The engine processes the results of the current step only after it launches the next step. The scheduler thus plans on a state that lags one step behind. A planner that waits for the latest results would instead leave the GPU idle for the whole planning time. \sys{} therefore keeps overlap scheduling and plans on the lagged state, so that its snapshot, exchange, search and rollout all overlap with the step in flight. Planning on a lagged state needs two corrections. First, the planner checks deadlines against the predicted start of the planned step rather than the current time. This start is the current time plus the remaining time of the step in flight and the expected planning time. \sys{} tracks this planning time as a moving average of recent solve times. Second, a paused prefill keeps its request slot until the engine has processed the results of all its chunks in flight. \sys{} then inserts its computed pages into the prefix cache and frees the slot.

Appendix~\ref{app:overhead} measures how much each of these four optimizations saves on production traffic.

\section{Experimental Configuration}
\label{app:config}

\begin{table}[t]
  \centering\footnotesize
  \caption{Configuration of the primary B300 experiments.}
  \label{tab:config}
  \vskip 0.05in
  \begin{tabular}{@{}llr@{}}
    \toprule
    Parameter & Symbol & Value \\
    \midrule
    KV page size & $b$ & 128 tokens \\
    Step token budget & $B$ & 8,192 tokens \\
    Step request limit & $N$ & 128 \\
    Step-time cap & $T_{\max}$ & 0.75\,s \\
    TTFT SLO & $D$ & 3\,s \\
    Prediction weight & $\lambda$ & 1/4 \\
    Urgency floor & $\epsilon$ & 0.05\,s \\
    Output-length clip & $\bar{c}$ & 4,096 tokens \\
    Step-time intercept & $\beta_0$ & 0.249\,s \\
    Cost per prompt token & $\beta_1$ & 2.6\,$\mu$s \\
    Cost per $10^9$ token pairs & $\beta_2$ & 0.141\,s \\
    Cost per host-loaded token & $\beta_h$ & 1\,$\mu$s \\
    Launch cost & $\beta_l$ & 4\,ms \\
    Initial decode-only step time & $\tau_d$ & 25\,ms \\
    Search orders $\times$ chunk modes & -- & 4 $\times$ 2 \\
    Search short list, local moves & -- & 16, 14 \\
    Search cap on scores, checks, time & -- & 24, 128, 100\,ms \\
    Rollout waits & $\mathcal{H}$ & $\{1, 2, 4\}$ steps \\
    Rollout margin & $\delta$ & 1 request \\
    Rollout gate & $n_{\min}$ & 32 decodes \\
    Predictor quantile, min.\ samples & $q$, $n_c$ & 1/2, 3 \\
    \bottomrule
  \end{tabular}
\end{table}

Table~\ref{tab:config} lists the values of the constants of Sections~\ref{sec:model} and~\ref{sec:sched} and Appendix~\ref{app:model}.

\paragraph{Simulator.}
\label{app:simulator}
As mentioned in Section~\ref{sec:eval-method}, the mixed-SLO study, the ablation and the load study run in a simulator, which must therefore reproduce the GPU runs request by request. The simulator models one serving instance and calls the planner code of \sys{} directly. It reproduces SGLang's whole-prompt admission, LPM ordering and priority queue with aging, host-cache eviction and reload, the one-step lag of overlap scheduling, and calibrated step and scheduler-CPU costs.

We calibrated the simulator against GPU runs in three ways. First, it follows the admission rule of SGLang, which admits a request only if its whole uncached prompt fits in the free and evictable KV and otherwise stops admitting until a running request finishes. Second, it models HiCache, which demotes evicted GPU pages to host memory and loads them back when a request reuses them. Third, its costs come from GPU measurements, namely the prefill floor, the decode time at each CUDA-graph batch size, the load-back rate and the scheduler CPU of each admission pass and planning round.

Before every primary B300 GPU experiment, we froze the prediction of the simulator. The GPU run then served as a held-out test of this prediction and afterwards joined the calibration set. We kept a change to the simulator only if no earlier GPU run got worse beyond a fixed tolerance. On held-out runs of production traffic, the per-request TTFT of the SGLang schedulers correlates with the GPU at 0.994--0.999, and calibration cut their mean absolute error from 3.9--7.9\,s to 0.7--2.6\,s. For the L-Eval and Mooncake runs of \sys{}, the frozen predictions of SLO attainment were within 0.2--1.2 points of the GPU result.

\section{Additional Results}
\label{app:results}

This appendix extends the evaluation of Section~\ref{sec:eval} with the paired runs of \sys{} and its planner, the gain of the rollout across loads and the details of the scheduling overhead.

\subsection{Rollout versus Planner}
\label{app:rollout-paired}

Table~\ref{tab:rollout-full} shows that \sys{} improves on its planner at every percentile, and most in the tail. The \sys{} values repeat Table~\ref{tab:main}, whereas each planner value comes from the planner run paired with \sys{}  and thus differs from Table~\ref{tab:main}. On L-Eval, the P90 and P95 TTFT of \sys{} stay below 1.6\,s in both windows, against 6.3--15.7\,s for the planner. On Mooncake, the P90 in the measurement window falls from 42.2\,s to 5.1\,s. As Section~\ref{sec:rollout-example} explains, the planner near capacity favors thin prefill steps, each of which schedules only a few waiting requests. \sys{} instead waits a few decode-only steps and schedules several of these requests in one joint prefill, so they no longer queue behind one thin step after another. The gain in attainment is also larger in the long burst, nearly three times that of the measurement window on L-Eval and about twice on Mooncake. A burst keeps many decodes running and the KV cache full, which is when waiting for decode releases pays off.

\begin{table*}[t]
  \centering\footnotesize
  \caption{\sys{} planner $\rightarrow$ \sys{}, same running worker processes, on the GPUs.}
  \label{tab:rollout-full}
  \vskip 0.05in
  \begin{tabular}{@{}llrrrrr@{}}
    \toprule
    Workload & Window & Attainment (\%) & P50 (s) & P90 (s) & P95 (s) & P99 (s) \\
    \midrule
    L-Eval & Measurement & 82.4 $\rightarrow$ 97.1 & 1.42 $\rightarrow$ 0.94 & 6.31 $\rightarrow$ 1.37 & 15.7 $\rightarrow$ 1.57 & 33.9 $\rightarrow$ 22.5 \\
    & Long burst & 58.8 $\rightarrow$ 100.0 & 2.54 $\rightarrow$ 0.83 & 8.32 $\rightarrow$ 1.18 & 9.81 $\rightarrow$ 1.34 & 18.8 $\rightarrow$ 2.34 \\
    \midrule
    Mooncake & Measurement & 79.9 $\rightarrow$ 88.5 & 0.90 $\rightarrow$ 0.68 & 42.2 $\rightarrow$ 5.14 & 251.1 $\rightarrow$ 99.0 & 511.8 $\rightarrow$ 386.4 \\
    & Long burst & 63.3 $\rightarrow$ 79.5 & 1.24 $\rightarrow$ 0.95 & 243.5 $\rightarrow$ 99.0 & 423.1 $\rightarrow$ 245.0 & 553.1 $\rightarrow$ 430.1 \\
    \bottomrule
  \end{tabular}
\end{table*}

\subsection{Sensitivity to Load}
\label{app:load}

The gain of the rollout grows with load. Table~\ref{tab:load} varies the load in simulation, with the L-Eval clock compressed 30--44$\times$ and Mooncake at up to 1.3$\times$ its base load, whereas the GPU runs of Section~\ref{sec:eval} use 36$\times$ and the base load. At 30$\times$, the rollout adds only 4--5 points. From 36$\times$ on, it adds 13--16 points in the measurement window and 31--40 points in the long burst. On Mooncake, the gain roughly doubles from the base load to 1.3$\times$ in both windows. As in the paired runs, the gain is larger in the long burst than in the measurement window at every load. A higher load, like a burst, keeps more decodes running, which is when waiting for their releases pays off.

\begin{table}[t]
  \centering\footnotesize
  \caption{Gain of \sys{} over its planner across loads, in points of SLO attainment, in simulation with 15 seeds for L-Eval and the Mooncake base load and 5 seeds otherwise. Higher-load settings often show larger gains.}
  \label{tab:load}
  \vskip 0.05in
  \begin{tabular}{@{}llrr@{}}
    \toprule
    Workload & Load & Measurement & Long burst \\
    \midrule
    L-Eval & 30$\times$ & +4.3 & +5.4 \\
    & 36$\times$ & +13.1 & +31.8 \\
    & 40$\times$ & +14.0 & +30.9 \\
    & 44$\times$ & +16.4 & +40.1 \\
    \midrule
    Mooncake & base & +6.3 & +11.8 \\
    & 1.15$\times$ & +7.4 & +14.2 \\
    & 1.3$\times$ & +14.0 & +22.4 \\
    \bottomrule
  \end{tabular}
\end{table}

\subsection{Scheduling Overhead Details}
\label{app:overhead}

We estimate the overhead by replaying the planning times of the planner's GPU run on production traffic. The replay holds every scheduling decision fixed and removes one optimization at a time. It thus gives a first-order estimate, which ignores how a slower planner would change later decisions. Table~\ref{tab:overhead-step} lists the extra CPU time and the extra exposed GPU idle per step without each optimization, and Table~\ref{tab:overhead-run} lists the resulting idle share of the whole run.

\begin{table}[t]
\centering\footnotesize
\caption{Extra scheduler CPU time / exposed GPU idle per step, in ms, by the number $W$ of waiting requests. Each row gives the increase when one optimization is removed. Decode-only rows cover only the steps that reuse the certificate. The numbers replay the planner's GPU run on production traffic. The exact search is a lower bound with a 2-s cap.}
\label{tab:overhead-step}
\vskip 0.05in
\setlength{\tabcolsep}{2pt}
\begin{tabular}{@{}llccc@{}}
\toprule
Removed & Steps & $W$ 1--7 & 8--31 & $\ge 32$ \\
\midrule
Certificate & decode-only & 9.7 / 5.4 & 12.2 / 8.1 & 26.3 / 22.8 \\
Bounded search & mixed & 34 / 30 & 431 / 430 & 513 / 510 \\
Numeric exchange & mixed & 10.5 / 7.2 & 10.0 / 9.0 & 9.9 / 7.5 \\
Numeric exchange & decode-only & 4.1 / 0.5 & 3.6 / 0.4 & 4.0 / 1.3 \\
One-step lag & mixed & 0 / 32.3 & 0 / 26.0 & 0 / 40.8 \\
One-step lag & decode-only & 0 / 10.6 & 0 / 11.8 & 0 / 11.9 \\
\bottomrule
\end{tabular}
\end{table}

The savings of the certificate grow with the queue length. Without the certificate, every decode-only step would search the waiting queue and expose an extra 5.4\,ms with fewer than eight waiting requests and 22.8\,ms with 32 or more. A burst lengthens the queue and, by filling the KV cache, makes decode-only steps common. The certificate therefore saves the most when it applies most often.

With the certificate and the solving budget, the search takes only 2--9\% of the planning CPU, whereas an exact search would cost far more without raising attainment. The cost of an exact search grows even faster with the queue length. It would expose an extra 30\,ms per mixed step with fewer than eight waiting requests and 430--510\,ms with more, and the idle share would reach at least 21.5\%. These values are lower bounds, because the exact search stops at 2\,s. In simulation on production traffic, a complete search took 4.7--30\,ms at the median and hit this cap at the 90th percentile once eight requests waited, against 0.55--3.8\,ms for the bounded search.

The numeric exchange saves about the same CPU time at every queue length, namely 10\,ms per mixed step and 4\,ms per decode-only step. On mixed steps, 7--9\,ms of this saving shows up as less GPU idle, whereas decode-only steps already hide nearly all of their planning. The measured run predates the numeric exchange and idled the GPU for 8.1\% of its time. With the exchange, this share falls to an estimated 5.0\%, close to the 4.7\% that sampled forward times give for LPM. The same sampling gives 7.5\% for the planner's own run, against the 8.1\% measured. This 5.0\% comes from the fixed-decision replay rather than from a measured end-to-end run.

The one-step lag costs no CPU time, yet it hides 26--41\,ms of planning per mixed step. Without the lag, the idle share would rise to 30.3\%, about as high as without the certificate. The two optimizations thus complement each other. The certificate shortens the planning of decode-only steps, and the lag hides the planning of mixed steps.

\end{document}

%% file: sec2_model_figure.tex
\providecommand{\figfont}{\fontsize{8}{9.6}\selectfont}
\providecommand{\figsmall}{\fontsize{6}{7.2}\selectfont}
\begin{tikzpicture}[x=1cm, y=1cm, font=\figfont,
    box/.style={rounded corners=3pt, line width=0.6pt},
    lbl/.style={font=\figsmall, inner sep=1pt},
    note/.style={font=\figsmall, text=black!60, inner sep=1pt},
    hdr/.style={font=\figfont\bfseries, anchor=west, inner sep=0pt},
    sub/.style={font=\figsmall, text=black!55, anchor=east, inner sep=0pt},
    cached/.style={draw=black!45, pattern=north east lines, pattern color=black!45},
    left/.style={draw=xblue!75, fill=xblue!9},
    now/.style={draw=xblue!75, fill=xblue!38},
    ctx/.style={draw=black!45, fill=black!16},
    tok/.style={draw=black!65, fill=black!62},
    reserve/.style={draw=black!50, densely dashed, fill=white},
    freep/.style={draw=black!40, fill=white},
    link/.style={-{Stealth[length=1.8mm, width=1.4mm]}, line width=0.7pt},
    tick/.style={draw=white, line width=0.5pt},
    ptick/.style={draw=xblue!45, line width=0.4pt},
    others/.style={fill=black!12, draw=black!55},
    dkv/.style={fill=black!30, draw=black!55},
    dend/.style={fill=black!30, draw=black!55, densely dashed},
    gfree/.style={fill=white, draw=black!55},
    opre/.style={fill=xorange!25, draw=xorange!90!black},
    bpre/.style={fill=xblue!20, draw=xblue},
    gdec/.style={fill=black!12, draw=black!55},
    axis/.style={draw=black!45, line width=0.4pt},
  ]
  \node[anchor=west, font=\figfont\bfseries] at (0,5.85) {(a) Prefill and decode compete for compute and memory};
  \begin{scope}[yshift=0.2cm]
  \draw[box, draw=xblue!70, fill=xblue!3] (0,3.25) rectangle (2.85,5.2);
  \node[hdr] at (0.13,4.95) {Prefill};
  \node[sub] at (2.73,4.95) {waiting};
  \foreach \y/\r in {4.27/1, 3.90/2, 3.53/3} \node[lbl, text=black!75] at (0.27,\y+0.12) {$r_{\r}$};
  \draw[cached] (0.5,4.27) rectangle (1.0,4.51);
  \draw[now] (1.0,4.27) rectangle (1.75,4.51);
  \draw[left] (1.75,4.27) rectangle (2.75,4.51);
  \foreach \x in {1.25,1.5} \draw[tick] (\x,4.28) -- (\x,4.50);
  \foreach \x in {2.0,2.25,2.5} \draw[ptick] (\x,4.28) -- (\x,4.50);
  \draw[cached] (0.5,3.90) rectangle (1.75,4.14);
  \draw[now] (1.75,3.90) rectangle (2.25,4.14);
  \draw[tick] (2.0,3.91) -- (2.0,4.13);
  \draw[cached] (0.5,3.53) rectangle (0.75,3.77);
  \draw[left] (0.75,3.53) rectangle (2.5,3.77);
  \foreach \x in {1.0,1.25,...,2.3} \draw[ptick] (\x,3.54) -- (\x,3.76);
  \draw[box, draw=black!50, fill=black!2] (4.15,3.25) rectangle (7.0,5.2);
  \node[hdr] at (4.28,4.95) {Decode};
  \node[sub] at (6.88,4.95) {running};
  \draw[ctx] (4.4,4.27) rectangle (6.3,4.51);   \draw[tok] (6.3,4.27) rectangle (6.44,4.51);
  \draw[ctx] (4.4,3.90) rectangle (5.0,4.14);   \draw[tok] (5.0,3.90) rectangle (5.14,4.14);
  \node[note, anchor=west] at (5.2,4.02) {+1 token per step};
  \draw[ctx] (4.4,3.53) rectangle (5.6,3.77);   \draw[tok, fill=xred!75, draw=xred!80!black] (5.6,3.53) rectangle (5.74,3.77);
  \node[note, anchor=west] at (5.8,3.65) {last token};
  \draw[link, xblue!80!black] (2.33,4.02) -- (4.15,4.02);
  \node[lbl, anchor=south] at (3.5,4.05) {first token};
  \node[lbl, anchor=north, font=\figsmall\bfseries] at (3.5,3.99) {TTFT};
  \draw[box, draw=black!50, fill=white] (0,0.3) rectangle (2.85,2.2);
  \node[hdr] at (0.13,1.95) {Compute};
  \node[sub] at (2.73,1.95) {one step};
  \foreach \x in {0.25,0.39,0.53} \draw[tok] (\x,1.33) rectangle ++(0.14,0.25);
  \draw[now] (0.67,1.33) rectangle (1.42,1.58) node[midway, lbl] {$r_1$};
  \draw[now] (1.42,1.33) rectangle (1.92,1.58) node[midway, lbl] {$r_2$};
  \draw[freep, densely dashed] (1.92,1.33) rectangle (2.6,1.58);
  \draw[black!55, decorate, decoration={brace, mirror, amplitude=2.5pt}] (0.25,1.27) -- (2.6,1.27);
  \node[note] at (1.43,1.06) {token budget, step time};
  \foreach \k in {0,...,7} {
    \pgfmathsetmacro{\cx}{0.45+0.28*\k}
    \ifnum\k<3 \fill[black!62] (\cx,0.70) circle (0.085);
    \else\ifnum\k<5 \filldraw[fill=xblue!38, draw=xblue!75] (\cx,0.70) circle (0.085);
    \else \draw[black!40] (\cx,0.70) circle (0.085); \fi\fi
  }
  \node[note] at (1.43,0.46) {request slots};
  \draw[box, draw=black!50, fill=white] (4.15,0.3) rectangle (7.0,2.2);
  \node[hdr] at (4.28,1.95) {Memory};
  \node[sub] at (6.88,1.95) {KV cache};
  \node[note, anchor=west] at (4.26,1.45) {GPU};
  \draw[ctx] (4.85,1.32) rectangle (5.6,1.58);
  \draw[reserve] (5.6,1.32) rectangle (5.92,1.58);
  \draw[now] (5.92,1.32) rectangle (6.27,1.58);
  \draw[cached] (6.27,1.32) rectangle (6.57,1.58);
  \draw[freep] (6.57,1.32) rectangle (6.85,1.58);
  \node[note, anchor=west] at (4.26,0.72) {host};
  \draw[cached] (4.85,0.59) rectangle (6.1,0.85);
  \draw[freep] (6.1,0.59) rectangle (6.85,0.85);
  \draw[-{Stealth[length=1.4mm]}, black!55, line width=0.5pt] (5.75,0.85) .. controls (5.8,1.1) and (6.3,1.05) .. (6.4,1.3);
  \node[note, anchor=east] at (5.72,1.07) {load};
  \draw[link, xblue!75] (0.95,3.25) -- (0.95,2.2);
  \draw[link, xblue!75] (2.25,3.25) -- (4.75,2.2);
  \draw[link, black!55] (4.75,3.25) -- (2.25,2.2);
  \draw[link, black!55] (6.05,3.25) -- (6.05,2.2);
  \node[lbl, font=\figsmall\itshape, fill=white] at (3.5,2.725) {compete};
  \node[note, anchor=east] at (0.88,2.72) {chunks};
  \node[note, anchor=west, align=left] at (6.12,2.72) {frees on\\finish};
  \end{scope}
  \begin{scope}[shift={(7.55,0)}]
  \node[anchor=west, font=\figfont\bfseries] at (0,5.85) {(b) The KV cache couples consecutive steps};
  \node[lbl, anchor=south west, font=\figsmall\bfseries] at (0.18,3.76) {step 0};
  \draw[others] (0.2,3.37) rectangle (1.1,3.73) node[midway, lbl] {decodes};
  \draw[dkv] (1.1,3.37) rectangle (1.5,3.73) node[midway, lbl] {$d_1$};
  \draw[dkv] (1.5,3.37) rectangle (1.9,3.73) node[midway, lbl] {$d_2$};
  \draw[gfree] (1.9,3.37) rectangle (2.7,3.73) node[midway, lbl, text=black!55] {free};
  \node[note, anchor=east] at (1.05,2.97) {waiting};
  \draw[gfree] (1.1,2.82) rectangle (1.9,3.12) node[midway, lbl, text=black] {$p_1$};
  \draw[gfree] (1.9,2.82) rectangle (2.7,3.12) node[midway, lbl, text=black] {$p_2$};
  \draw[link, black!55, line width=0.6pt] (2.8,3.65) -- (3.42,4.79);
  \draw[link, black!55, line width=0.6pt] (2.8,3.45) -- (3.42,2.32);
  \fill[xorange!5, rounded corners=4pt] (3.3,3.25) rectangle (9.2,5.61);
  \node[hdr, text=xorange!85!black] at (3.45,5.37) {Greedy planner};
  \node[note, anchor=west] at (5.38,5.37) {prefills $p_1$ at once};
  \node[note, anchor=south west] at (3.47,4.99) {step 1};
  \node[note, anchor=south west] at (6.37,4.99) {step 2};
  \node[note, anchor=south east] at (8.92,4.99) {$p_1$ now decodes};
  \draw[others] (3.5,4.61) rectangle (4.4,4.97) node[midway, lbl] {decodes};
  \draw[dend] (4.4,4.61) rectangle (4.8,4.97) node[midway, lbl] {$d_1$};
  \draw[dend] (4.8,4.61) rectangle (5.2,4.97) node[midway, lbl] {$d_2$};
  \draw[opre] (5.2,4.61) rectangle (6.0,4.97) node[midway, lbl] {$p_1$};
  \draw[others] (6.4,4.61) rectangle (7.3,4.97) node[midway, lbl] {decodes};
  \draw[opre] (7.3,4.61) rectangle (8.1,4.97) node[midway, lbl] {$p_2$};
  \draw[dkv] (8.1,4.61) rectangle (8.9,4.97) node[midway, lbl] {$p_1$};
  \fill[black!70] (6.0,4.19) -- ++(-0.06,0.1) -- ++(0.12,0) -- cycle;
  \node[lbl, anchor=south] at (6.0,4.28) {$d_1$, $d_2$ end};
  \draw[opre] (3.5,3.93) rectangle (6.0,4.18) node[midway, lbl] {step 1: prefill $p_1$};
  \draw[opre] (6.0,3.93) rectangle (8.5,4.18);
  \node[lbl, anchor=west] at (6.08,4.05) {step 2: prefill $p_2$};
  \draw[axis] (3.5,3.86) -- (9.0,3.86);
  \foreach \t in {0,...,5} {
    \draw[axis] ({3.5+\t},3.86) -- ({3.5+\t},3.81);
    \node[lbl, anchor=north, text=black!55] at ({3.5+\t},3.80) {0.\t};
  }
  \node[lbl, anchor=west, text=black!55] at (9.0,3.86) {s};
  \draw[xred, densely dashed, line width=0.7pt] (8.0,3.80) -- (8.0,4.28);
  \node[lbl, anchor=south, text=xred!85!black] at (8.0,4.28) {deadline};
  \node[lbl, anchor=north, text=xblue!85!black] at (6.0,3.55) {$p_1$ on time};
  \node[lbl, anchor=north, text=xred!85!black] at (8.5,3.55) {$p_2$ late};
  \fill[xblue!5, rounded corners=4pt] (3.3,0.78) rectangle (9.2,3.14);
  \node[hdr, text=xblue!85!black] at (3.45,2.90) {With rollout};
  \node[note, anchor=west] at (5.05,2.90) {waits for $d_1$, $d_2$ to release};
  \node[note, anchor=south west] at (3.47,2.52) {step 1};
  \node[note, anchor=south west] at (6.37,2.52) {step 2};
  \draw[others] (3.5,2.14) rectangle (4.4,2.50) node[midway, lbl] {decodes};
  \draw[dend] (4.4,2.14) rectangle (4.8,2.50) node[midway, lbl] {$d_1$};
  \draw[dend] (4.8,2.14) rectangle (5.2,2.50) node[midway, lbl] {$d_2$};
  \draw[gfree] (5.2,2.14) rectangle (6.0,2.50) node[midway, lbl, text=black!55] {free};
  \draw[others] (6.4,2.14) rectangle (7.3,2.50) node[midway, lbl] {decodes};
  \draw[bpre] (7.3,2.14) rectangle (8.1,2.50) node[midway, lbl] {$p_1$};
  \draw[bpre] (8.1,2.14) rectangle (8.9,2.50) node[midway, lbl] {$p_2$};
  \fill[black!70] (3.8,1.72) -- ++(-0.06,0.1) -- ++(0.12,0) -- cycle;
  \node[lbl, anchor=south west] at (3.6,1.81) {step 1: decode only, then $d_1$, $d_2$ end};
  \draw[gdec] (3.5,1.46) rectangle (3.8,1.71);
  \draw[bpre] (3.8,1.46) rectangle (6.8,1.71) node[midway, lbl] {step 2: prefill $p_1$ and $p_2$};
  \draw[axis] (3.5,1.39) -- (9.0,1.39);
  \foreach \t in {0,...,5} {
    \draw[axis] ({3.5+\t},1.39) -- ({3.5+\t},1.34);
    \node[lbl, anchor=north, text=black!55] at ({3.5+\t},1.33) {0.\t};
  }
  \node[lbl, anchor=west, text=black!55] at (9.0,1.39) {s};
  \draw[xred, densely dashed, line width=0.7pt] (8.0,1.33) -- (8.0,1.81);
  \node[lbl, anchor=north, text=xblue!85!black] at (6.8,1.08) {$p_1$, $p_2$ on time};
  \foreach \st/\tx/\y in {cached/cached prefix/2.4, left/prompt left to compute/2.1, now/computed in this step/1.8,
                          ctx/decode KV/1.5, reserve/decode reserve/0.9, dend/decode in its last step/0.6, freep/free/0.3} {
    \draw[\st] (0.2,\y-0.08) rectangle ++(0.28,0.16);
    \node[note, anchor=west, text=black!70] at (0.53,\y) {\tx};
  }
  \draw[tok] (0.29,1.12) rectangle ++(0.1,0.16);
  \node[note, anchor=west, text=black!70] at (0.53,1.2) {new token};
  \end{scope}
  \draw[black!40, densely dashed, -{Stealth[length=1.6mm]}] (7.0,2.2) .. controls (7.3,2.6) and (7.4,3.4) .. (7.68,3.58);
\end{tikzpicture}

%% file: full_scheduling_formulation.tex
\section{Formulation Details}
\label{app:full-formulation}

This appendix states the assumptions behind Problem~(\ref{eq:prog}) and the Bellman equation~(\ref{eq:bellman}) and gives the details that Section~\ref{sec:model} abbreviates. Table~\ref{tab:notation} in Appendix~\ref{app:model} lists the notations.

\paragraph{Domain of the idealization.}
We consider a finite arrival population and proper policies that eventually
drain it. Active engine steps have a positive lower-bound duration. The
conditional arrival and output-length laws are assumed known and Markov
given $S_j$ for the Bellman formulation. For deadline accounting, every modeled active step lasts less than $D$.
We assume $T_{\max}<D$ for prefill steps and $T_j(\mathbf{0})<D$ for
decode-only steps. Thus a request arriving during a step cannot expire
before the next boundary at which it joins $W$. If $W=R=\emptyset$ while future arrivals
remain, an idle transition advances to the next arrival with zero cost,
and the displayed engine-step constraints apply to active steps.
These are assumptions of the mathematical model. Runtime cost estimates,
learned output-length predictions and the one-step scheduling lag do not
guarantee the model's duration cap or exact transition law.

\paragraph{Prefix cache.}
$\Hit(i, \mathcal{K})$ is the reusable prefix length, capped at $b\lfloor(L_i-1)/b\rfloor$ so that the final prompt token is recomputed, which makes $u_i \ge 1$. A step adds the full pages it computes to the cache and evicts unused pages in Least-Recently-Used (LRU) order, and $\LRU(\mathcal{K}, x)$ denotes the cache after a step that executes decision $x$.

\paragraph{Cost Estimation.}
$T_j(x)$ is the duration assumed by the planning model for $x$ together with the running decodes. It grows with the number of prompt tokens, their attention over cached prefixes and the loads from host memory. It  is calibrated offline and corrected online. Both $T_j(x)$ and $\KV_j(x)$ depend on the cache and the running decodes at $t_j$, and we drop the subscript $j$ where the step is clear. Appendix~\ref{app:model} gives their exact form.

\paragraph{Decode-only steps.}
A decode-only action is available when $R_j\ne\emptyset$, even if the future-output reserve exceeds free KV. The engine's native decode-headroom and retraction safeguards still apply, so the prefill-admission constraint~(\ref{eq:P-kv}) does not prohibit mandatory decoding.

\paragraph{Dynamics.}
$O_i$ is the eventual output length of request $i$, unknown when planning, and $\mathcal{G}_j=\{i\in\mathcal{C}_j(x_j):O_i=1\}$ holds the requests whose first token is also their last. A decode emits one token per step, so the decodes that finish are $\mathcal{F}_j = \{ m \in R_j : o_m + 1 = O_m \}$. Every active decode adds one token to $o_m$ per step, and every request in $\mathcal{C}_j(x_j)\setminus\mathcal{G}_j$ starts decoding with $o_i = 1$. Requests in $\mathcal{G}_j$ have already completed and do not enter $R_{j+1}$. Section~\ref{sec:model} omits them for clarity, because they are rare. They make up 0.6\% of Mooncake requests and none of the production or L-Eval requests. With them, constraint~(\ref{eq:P-run}) becomes $R_{j+1} = ( R_j \setminus \mathcal{F}_j ) \cup ( \mathcal{C}_j(x_j) \setminus \mathcal{G}_j )$, and the outcome of a step becomes $\omega_j = (\mathcal{V}_j, \mathcal{F}_j, \mathcal{G}_j)$.

\paragraph{Bellman equation.}
The expectation in~(\ref{eq:bellman}) is over arrivals and the termination outcomes of existing decodes and newly completed prefills, conditional on the current state. Requests arrive over a finite period, and $J^*(S) = 0$ in every state in which no request waits or will arrive. An optimal policy for~(\ref{eq:prog}) executes a minimizer of~(\ref{eq:bellman}) in every state.

%% file: refs.bib
@book{camacho2007mpc,
  author    = {Camacho, Eduardo F. and Bordons, Carlos},
  title     = {Model Predictive Control},
  edition   = {2nd},
  publisher = {Springer},
  address   = {London},
  year      = {2007},
  series    = {Advanced Textbooks in Control and Signal Processing},
  doi       = {10.1007/978-0-85729-398-5}
}

@inproceedings{orca,
  author    = {Gyeong-In Yu and Joo Seong Jeong and Geon-Woo Kim and Soojeong Kim and Byung-Gon Chun},
  title     = {Orca: A Distributed Serving System for {Transformer-Based} Generative Models},
  booktitle = {16th USENIX Symposium on Operating Systems Design and Implementation (OSDI)},
  year      = {2022}
}

@inproceedings{vllm,
  author    = {Woosuk Kwon and Zhuohan Li and Siyuan Zhuang and Ying Sheng and Lianmin Zheng and Cody Hao Yu and Joseph E. Gonzalez and Hao Zhang and Ion Stoica},
  title     = {Efficient Memory Management for Large Language Model Serving with {PagedAttention}},
  booktitle = {29th Symposium on Operating Systems Principles (SOSP)},
  year      = {2023}
}

@inproceedings{sarathi,
  author    = {Amey Agrawal and Nitin Kedia and Ashish Panwar and Jayashree Mohan and Nipun Kwatra and Bhargav S. Gulavani and Alexey Tumanov and Ramachandran Ramjee},
  title     = {Taming Throughput-Latency Tradeoff in {LLM} Inference with {Sarathi-Serve}},
  booktitle = {18th USENIX Symposium on Operating Systems Design and Implementation (OSDI)},
  year      = {2024}
}

@inproceedings{sglang,
  author    = {Lianmin Zheng and Liangsheng Yin and Zhiqiang Xie and Chuyue Sun and Jeff Huang and Cody Hao Yu and Shiyi Cao and Christos Kozyrakis and Ion Stoica and Joseph E. Gonzalez and Clark Barrett and Ying Sheng},
  title     = {{SGLang}: Efficient Execution of Structured Language Model Programs},
  booktitle = {Advances in Neural Information Processing Systems (NeurIPS)},
  year      = {2024}
}

@inproceedings{distserve,
  author    = {Yinmin Zhong and Shengyu Liu and Junda Chen and Jianbo Hu and Yibo Zhu and Xuanzhe Liu and Xin Jin and Hao Zhang},
  title     = {{DistServe}: Disaggregating Prefill and Decoding for Goodput-optimized Large Language Model Serving},
  booktitle = {18th USENIX Symposium on Operating Systems Design and Implementation (OSDI)},
  year      = {2024}
}

@inproceedings{splitwise,
  author    = {Pratyush Patel and Esha Choukse and Chaojie Zhang and Aashaka Shah and {\'I}{\~n}igo Goiri and Saeed Maleki and Ricardo Bianchini},
  title     = {Splitwise: Efficient Generative {LLM} Inference Using Phase Splitting},
  booktitle = {51st ACM/IEEE Annual International Symposium on Computer Architecture (ISCA)},
  year      = {2024}
}

@inproceedings{mooncake,
  author    = {Ruoyu Qin and Zheming Li and Weiran He and Jialei Cui and Feng Ren and Mingxing Zhang and Yongwei Wu and Weimin Zheng and Xinran Xu},
  title     = {Mooncake: Trading More Storage for Less Computation --- A {KVCache}-centric Architecture for Serving {LLM} Chatbot},
  booktitle = {23rd USENIX Conference on File and Storage Technologies (FAST)},
  year      = {2025}
}

@inproceedings{fastserve,
  author    = {Bingyang Wu and Yinmin Zhong and Zili Zhang and Shengyu Liu and Fangyue Liu and Yuanhang Sun and Gang Huang and Xuanzhe Liu and Xin Jin},
  title     = {{FastServe}: Iteration-Level Preemptive Scheduling for Large Language Model Inference},
  booktitle = {23rd USENIX Symposium on Networked Systems Design and Implementation (NSDI)},
  year      = {2026}
}

@inproceedings{ltr,
  author    = {Yichao Fu and Siqi Zhu and Runlong Su and Aurick Qiao and Ion Stoica and Hao Zhang},
  title     = {Efficient {LLM} Scheduling by Learning to Rank},
  booktitle = {Advances in Neural Information Processing Systems (NeurIPS)},
  year      = {2024}
}

@inproceedings{beyondprediction,
  author    = {Yueying Li and Yuanfan Chen and Jiayang Chen and Esha Choukse and Haoran Qiu and G. Edward Suh and Rodrigo Fonseca and Ziv Scully and Udit Gupta},
  title     = {Beyond Prediction: Tail-Aware Scheduling for {LLM} Inference},
  booktitle = {International Conference on Machine Learning (ICML)},
  year      = {2026}
}

@inproceedings{plaserve,
  author    = {Jianshu She and Zonghang Li and Hongchao Du and Shangyu Wu and Wenhao Zheng and Eric P. Xing and Zhengzhong Liu and Huaxiu Yao and Jason Xue and Qirong Ho},
  title     = {{PLA-Serve}: A Prefill-Length-Aware {LLM} Serving System},
  booktitle = {Proceedings of Machine Learning and Systems (MLSys)},
  year      = {2026},
  note      = {arXiv:2601.11589, titled {LAPS}}
}

@inproceedings{qlm,
  author    = {Archit Patke and Dhemath Reddy and Saurabh Jha and Haoran Qiu and Christian Pinto and Chandra Narayanaswami and Zbigniew Kalbarczyk and Ravishankar Iyer},
  title     = {Queue Management for {SLO}-Oriented Large Language Model Serving},
  booktitle = {ACM Symposium on Cloud Computing (SoCC)},
  year      = {2024}
}

@misc{kairos,
  author       = {Qipeng Wang},
  title        = {Taming Request Imbalance: {SLO}-Aware Scheduling for Disaggregated {LLM} Inference},
  howpublished = {arXiv:2605.02329},
  year         = {2026}
}

@misc{ascendra,
  author       = {Azam Ikram and Xiang Li and Sameh Elnikety and Saurabh Bagchi},
  title        = {Ascendra: Dynamic Request Prioritization for Efficient {LLM} Serving},
  howpublished = {arXiv:2504.20828},
  year         = {2025}
}

@misc{niyama,
  author       = {Kanishk Goel and Jayashree Mohan and Nipun Kwatra and Ravi Shreyas Anupindi and Ramachandran Ramjee},
  title        = {Niyama: Breaking the Silos of {LLM} Inference Serving},
  howpublished = {arXiv:2503.22562},
  year         = {2025}
}

@misc{cascade,
  author       = {Muhammad Adnan and Rohan Mahapatra and Prashant J. Nair and Daniel Berger and Pantea Zardoshti and Rodrigo Fonseca and Esha Choukse},
  title        = {Cascade: Exploiting {SLO}-Aware Latency Budget for Fair and High Goodput {LLM} Inference Serving},
  howpublished = {arXiv:2608.06557},
  year         = {2026}
}

@inproceedings{superinfer,
  author    = {Jiahuan Yu and Mingtao Hu and Zichao Lin and Minjia Zhang},
  title     = {{SuperInfer}: {SLO}-Aware Rotary Scheduling and Memory Management for {LLM} Inference on Superchips},
  booktitle = {Proceedings of Machine Learning and Systems (MLSys)},
  year      = {2026}
}

@inproceedings{preble,
  author    = {Vikranth Srivatsa and Zijian He and Reyna Abhyankar and Dongming Li and Yiying Zhang},
  title     = {Preble: Efficient Distributed Prompt Scheduling for {LLM} Serving},
  booktitle = {International Conference on Learning Representations (ICLR)},
  year      = {2025}
}

@inproceedings{prefixoutlen,
  author    = {I{\~n}aki Arango and Ayush Noori and Yepeng Huang and Rana Shahout and Minlan Yu},
  title     = {Prefix and Output Length-Aware Scheduling for Efficient Online {LLM} Inference},
  booktitle = {ICLR 2025 Workshop on Sparsity in LLMs (SLLM)},
  year      = {2025}
}

@inproceedings{pastfuture,
  author    = {Ruihao Gong and Shihao Bai and Siyu Wu and Yunqian Fan and Zaijun Wang and Xiuhong Li and Hailong Yang and Xianglong Liu},
  title     = {Past-Future Scheduler for {LLM} Serving under {SLA} Guarantees},
  booktitle = {30th ACM International Conference on Architectural Support for Programming Languages and Operating Systems (ASPLOS)},
  year      = {2025}
}

@misc{mcsf,
  author       = {Patrick Jaillet and Jiashuo Jiang and Konstantina Mellou and Marco Molinaro and Chara Podimata and Zijie Zhou},
  title        = {Online Scheduling for {LLM} Inference with {KV} Cache Constraints},
  howpublished = {arXiv:2502.07115},
  year         = {2025}
}

@misc{wait,
  author       = {Ruicheng Ao and Gan Luo and David Simchi-Levi and Xinshang Wang},
  title        = {Optimizing {LLM} Inference: Fluid-Guided Online Scheduling with Memory Constraints},
  howpublished = {arXiv:2504.11320},
  year         = {2025}
}

@misc{sbs,
  author       = {Jian Tian and Shuailong Li and Yang Cao and Wenbo Cui and Minghan Zhu and Wenkang Wu and Jianming Zhang and Yanpeng Wang and Zhiwen Xiao and Zhenyu Hou and Dou Shen},
  title        = {Staggered Batch Scheduling: Co-optimizing Time-to-First-Token and Throughput for High-Efficiency {LLM} Inference},
  howpublished = {arXiv:2512.16134},
  year         = {2025}
}

@article{bertsekas1997rollout,
  author  = {Dimitri P. Bertsekas and John N. Tsitsiklis and Cynara Wu},
  title   = {Rollout Algorithms for Combinatorial Optimization},
  journal = {Journal of Heuristics},
  volume  = {3},
  number  = {3},
  pages   = {245--262},
  year    = {1997}
}

@inproceedings{leval,
  author    = {Chenxin An and Shansan Gong and Ming Zhong and Xingjian Zhao and Mukai Li and Jun Zhang and Lingpeng Kong and Xipeng Qiu},
  title     = {{L-Eval}: Instituting Standardized Evaluation for Long Context Language Models},
  booktitle = {62nd Annual Meeting of the Association for Computational Linguistics (ACL)},
  year      = {2024}
}

@inproceedings{klpm,
  author    = {Gregory Dexter and Shao Tang and Ata Fatahi Baarzi and Qingquan Song and Tejas Dharamsi and Aman Gupta},
  title     = {{LLM} Query Scheduling with Prefix Reuse and Latency Constraints},
  booktitle = {Advances in Neural Information Processing Systems (NeurIPS)},
  year      = {2025}
}

@misc{andes,
  author       = {Jiachen Liu and Jae-Won Chung and Zhiyu Wu and Fan Lai and Myungjin Lee and Mosharaf Chowdhury},
  title        = {Andes: Defining and Enhancing Quality-of-Experience in {LLM}-Based Text Streaming Services},
  howpublished = {arXiv:2404.16283},
  year         = {2024}
}

@article{aptserve,
  author  = {Shihong Gao and Xin Zhang and Yanyan Shen and Lei Chen},
  title   = {{Apt-Serve}: Adaptive Request Scheduling on Hybrid Cache for Scalable {LLM} Inference Serving},
  journal = {Proceedings of the ACM on Management of Data (SIGMOD)},
  year    = {2025},
  note    = {arXiv:2504.07494}
}

@misc{flowprefill,
  author       = {{Chia-chi} Hsieh and Zan Zong and Xinyang Chen and Jianjiang Li and Jidong Zhai and Lijie Wen},
  title        = {{FlowPrefill}: Decoupling Preemption from Prefill Scheduling Granularity to Mitigate Head-of-Line Blocking in {LLM} Serving},
  howpublished = {arXiv:2602.16603},
  year         = {2026}
}

@misc{hicache,
  author       = {Zhiqiang Xie},
  title        = {{SGLang HiCache}: Fast Hierarchical {KV} Caching with Your Favorite Storage Backends},
  howpublished = {LMSYS blog, \url{https://lmsys.org/blog/2025-09-10-sglang-hicache}},
  month        = sep,
  year         = {2025}
}

@article{qwen3,
  title = {{Qwen3} Technical Report},
  author = {An Yang and Anfeng Li and Baosong Yang and Beichen Zhang and Binyuan Hui and Bo Zheng and Bowen Yu and Chang Gao and Chengen Huang and Chenxu Lv and Chujie Zheng and Dayiheng Liu and Fan Zhou and Fei Huang and Feng Hu and Hao Ge and Haoran Wei and Huan Lin and Jialong Tang and Jian Yang and Jianhong Tu and Jianwei Zhang and Jianxin Yang and Jiaxi Yang and Jing Zhou and Jingren Zhou and Junyang Lin and Kai Dang and Keqin Bao and Kexin Yang and Le Yu and Lianghao Deng and Mei Li and Mingfeng Xue and Mingze Li and Pei Zhang and Peng Wang and Qin Zhu and Rui Men and Ruize Gao and Shixuan Liu and Shuang Luo and Tianhao Li and Tianyi Tang and Wenbiao Yin and Xingzhang Ren and Xinyu Wang and Xinyu Zhang and Xuancheng Ren and Yang Fan and Yang Su and Yichang Zhang and Yinger Zhang and Yu Wan and Yuqiong Liu and Zekun Wang and Zeyu Cui and Zhenru Zhang and Zhipeng Zhou and Zihan Qiu},
  journal = {arXiv preprint arXiv:2505.09388},
  year = {2025},
  url = {https://arxiv.org/abs/2505.09388}
}

@misc{dynosim,
  author       = {Yongming Ding and Rudy Pei and Hongkuan Zhou and Ryan Olson and Alec Flowers and Vikram Sharma Mailthody},
  title        = {{DynoSim}: Simulating the {Pareto} Frontier},
  howpublished = {NVIDIA Technical Blog, \url{https://developer.nvidia.com/blog/dynosim-simulating-the-pareto-frontier/}},
  year         = {2026}
}
